\documentclass[11pt,letterpaper]{article}

\usepackage[T1]{fontenc}
\usepackage{geometry}
\usepackage[articletitle, doi]{achemso}
\makeatletter

\providecommand*\@mcitecorrectmaxwidthsubitem{0}
\makeatother
\usepackage{url}

\usepackage{amsmath}
\usepackage{libertine}
\usepackage[libertine]{newtxmath}
\usepackage{microtype}

\usepackage{graphicx}
\usepackage{xcolor}
\definecolor{accent}{HTML}{1F4E79}
\usepackage{array}
\usepackage{multirow}
\usepackage{float}
\usepackage{caption}
\floatstyle{ruled}
\newfloat{algorithm}{tbp}{loa}
\floatname{algorithm}{Algorithm}
\floatstyle{plain}
\newsavebox{\panelbox}

\usepackage{titlesec}
\titleformat{\section}{\Large\sffamily\bfseries}{\thesection}{0.6em}{}
\titleformat{\subsection}{\large\sffamily\bfseries}{\thesubsection}{0.6em}{}
\usepackage{abstract}

\usepackage{fancyhdr}
\usepackage{lineno}
\newcommand*\patchAmsMathEnvironmentForLineno[1]{%
  \expandafter\let\csname old#1\expandafter\endcsname\csname #1\endcsname
  \expandafter\let\csname oldend#1\expandafter\endcsname\csname end#1\endcsname
  \renewenvironment{#1}%
    {\linenomath\csname old#1\endcsname}%
    {\csname oldend#1\endcsname\endlinenomath}}
\newcommand*\patchBothAmsMathEnvironmentsForLineno[1]{%
  \patchAmsMathEnvironmentForLineno{#1}%
  \patchAmsMathEnvironmentForLineno{#1*}}
\AtBeginDocument{%
  \patchBothAmsMathEnvironmentsForLineno{equation}%
  \patchBothAmsMathEnvironmentsForLineno{align}%
  \patchBothAmsMathEnvironmentsForLineno{gather}}

\usepackage{authblk}
\author[1,*]{Jiaqi Zheng}
\author[2,3]{Jerzy Cioslowski}
\author[1]{Tianbo Li}
\author[1,4]{Zekun Shi}
\affil[1]{Sea AI Lab, 1 Fusionopolis Place, \#17-10, Galaxis, Singapore 138522}
\affil[2]{Institute of Physics, University of Szczecin, Wielkopolska 15, 70-451 Szczecin, Poland}
\affil[3]{Institute for Functional Intelligent Materials, National University of Singapore,
  4 Science Drive 2, Singapore 117544}
\affil[4]{Department of Computer Science, National University of Singapore, 13 Computing Drive,
  Singapore 117417}

\title{A unified GPU-native framework for computation of electron repulsion integrals in molecules and solids}
\date{*Email: zhengjq@sea.com}

\makeatletter
\renewcommand{\@maketitle}{%
  \newpage
  \begin{center}%
    {\LARGE \@title \par}%
    \vskip 0.8em
    {\large \lineskip .5em \@author\par}%
    \vskip 0.6em
    {\large \@date}%
  \end{center}%
  \par \vskip -1.5em}
\makeatother
\usepackage[colorlinks, allcolors=accent]{hyperref}

\begin{document}

\maketitle

\begin{abstract}
Virtually all electronic structure calculations rely on efficient evaluation of the electron
repulsion integrals (ERIs), but on graphics processing units (GPUs), their screening and
scheduling are usually designed separately for each quantum-chemical formalism. In our
unified framework, the ERIs of molecules and solids are integrals between two Gaussian charge
distributions, and computations differ only in the distributions, the integral evaluator, and the
final step consuming the integrals. The framework is GPU-native: every stage runs on
the GPU, where one sort per batch screens the integrals, selects their precision, and groups similar
ones. Our implementation, GBra, is the fastest code tested for direct Coulomb and
exchange builds, density fitting and its derivatives, and periodic range-separated density fitting.
For ten benzene molecules (def2-TZVP), its direct build on one A100 GPU is $61\times$ faster than
PySCF on 96 processor cores and about $2.4\times$ faster than GPU4PySCF, and scales almost ideally on
multiple GPUs.
\par\vspace{6pt}\noindent\textbf{Keywords:} electron repulsion integrals, GPU computation,
density fitting, periodic systems
\end{abstract}

\section{Introduction}
\label{sec:intro}

An approach to the computation on graphics processing units (GPUs) of electron repulsion
integrals (ERIs) over Gaussian basis functions that employs a unified GPU-native framework is shown to
substantially outperform all of its previously published competitors, in which the algorithms that
screen and schedule the ERIs are usually designed separately for each type of calculation. For
example, in calculations involving the Hartree--Fock (HF) and hybrid density functional theory (DFT)
formalisms, the Coulomb and exchange matrices, $\mathbf{J}$ and $\mathbf{K}$, are built in each
self-consistent field (SCF) iteration, either directly from the four-center ERIs\cite{Almlof1982} or by
density fitting (DF) that approximates them with three- and two-center
ERIs.\cite{Whitten1973,Dunlap1979,Vahtras1993,Weigend2002} On the other hand, analytic nuclear
gradients and Hessians require the derivatives of these
integrals.\cite{Bostrom2013,Deglmann2004} In periodic
systems, the integrals are also summed over the lattice images of the basis functions, for example in
range-separated Gaussian density fitting (RSGDF).\cite{Ye2021} These calculations use different ERIs, but
all of the ERIs are of one kind: two-electron integrals between two charge distributions, or derivatives
of such integrals.

GPUs offer much higher arithmetic throughput and memory bandwidth than
central processing units (CPUs), but they reach it only when many threads do the same work at the same
time. ERIs do not provide such uniform work, for three reasons. First, many of the integrals are
negligible and are screened out. Which ones remain depends on the molecule or solid and, when the
integrals are contracted with a density matrix, also on that matrix. Second, the cost of an integral
depends on the angular momenta and the contraction of its basis functions. High angular momenta also
need more registers and memory, which limits the number of threads that can run at the same time. Third,
the integrals differ widely in magnitude. The large ones need double precision (FP64), but single
precision (FP32), which is faster on GPUs, is enough for the small ones.\cite{Luehr2011} An efficient
algorithm must therefore turn this irregular work into uniform work, in addition to evaluating the
integrals quickly. If the host prepares the uniform work, data must also move between the host and the
GPU.

ERIs were first evaluated on GPUs nearly two decades ago,\cite{Yasuda2008,Ufimtsev2008} and later work
has addressed each of these difficulties. Specialized kernels have made integrals of high angular
momentum efficient on GPUs.\cite{Asadchev2010,Asadchev2023a,Asadchev2023b,Wu2026} To give the threads of
a kernel similar work, Fock-build algorithms group the shell pairs into batches of the same angular
momentum and contraction, and they screen whole batches before a kernel is
launched.\cite{Barca2020,Li2025,Palethorpe2024} Dynamic precision evaluates only the largest integrals in
FP64.\cite{Luehr2011} The range of calculations has grown as well. GPU codes now compute HF and DFT
energies and gradients with DF\cite{Stocks2024,Wu2025} and Hessians,\cite{Wu2025} run on several
GPUs,\cite{Manathunga2021,Alkan2024,Palethorpe2024,Stocks2024} and treat periodic
systems.\cite{Wang2024,Sun2026}

Some of these approaches involve reusing their integral code for several types of ERIs. For example, GPU4PySCF adapts its
four-center kernels to the three-center ERIs of DF,\cite{Wu2025} and the periodic exchange build of
TeraChem reuses most of its molecular exchange algorithm.\cite{Wang2024} However, the algorithm around the kernels is shared less
among different types of builds. This algorithm screens and orders the integrals, chooses their precision, launches the
kernels, and divides the work among the GPUs, and it is usually designed for one type of build. There are
separate algorithms, for example, for building $\mathbf{J}$ and $\mathbf{K}$ together from the
four-center ERIs,\cite{Barca2020} for building them separately,\cite{Palethorpe2024} for building
$\mathbf{J}$ with DF,\cite{WilliamsYoung2023} and for the energies of HF with
DF and their gradients.\cite{Stocks2024} Each of them organizes its integrals in its own way.
Consequently, supporting another type of
integral, or another use of the same integrals, often means designing these steps again, and an
improvement in one algorithm does not automatically carry over to the others.

In this work, we treat all of these computations as one problem: two-electron integrals between a bra and
a ket Gaussian charge distribution, $(\chi_p|g|\chi_q)$, over the bra--ket tuples that survive screening.
The computations differ in only three components. The first is the distributions on each side, which are
shell pairs of basis functions, auxiliary functions, or pairs of lattice images. The second is the
evaluator, which fixes the operator $g$ and the derivative order. The third is the epilogue, which
consumes each block of integrals as it is computed. One framework, with these three components as its
parameters, serves the direct J/K build, the DF integral build, the two-electron parts of the DF gradient
and Hessian, and the short-range integrals of RSGDF.

The framework is also {\em GPU-native}: it is designed for parallel execution rather than ported from a CPU algorithm. Every stage, from the screening
to the epilogue, runs on the GPU, and the data and the output stay in GPU memory. On one GPU, the host only enumerates
the batches of tuples and launches the kernels, and no data are ever copied from the GPU to the
host. On several GPUs, each contraction exchanges only its inputs and its outputs.

The novel contributions of this work are as follows:
\begin{itemize}
  \item A unified formulation of the ERI computations of molecules and solids as integrals between charge
    distributions. The distribution lists, the evaluator, and the epilogue specify a computation.
  \item A GPU-native algorithm that all of these computations share. For each batch of tuples, one sort on
    the GPU screens the tuples, separates those evaluated in FP32 from those evaluated in FP64, and groups
    them by angular momentum and primitive count. Persistent thread blocks then process the sorted tuples
    without synchronization with the host. An extension to several GPUs balances their run time or their
    memory, and it assigns the work without communication.
  \item An implementation in GBra, a package that we wrote from scratch for GPUs, and benchmarks against
    CPU and GPU codes for molecules and solids. GBra turns out to be the fastest code in every integral build
    tested. For ten benzene molecules with the def2-TZVP basis, its direct J/K build on one GPU is
    $61\times$ faster than PySCF\cite{Sun2026} on 96 CPU cores and about $2.4\times$ faster than
    GPU4PySCF,\cite{Li2025,Wu2025} and it is $7.89\times$ faster on eight GPUs than on one. This enhanced
    performance carries over to complete HF calculations and geometry optimizations.
\end{itemize}

In Section~\ref{sec:framework} of this paper, the framework and its extension to several GPUs are presented.
The actual implementation, the definitions of the workloads, and the results of numerical benchmarks are
discussed in detail in Section~\ref{sec:applications}, followed by the conclusions in
Section~\ref{sec:conclusions}.

\section{A unified GPU-native framework for integral computation}
\label{sec:framework}

\subsection{Integrals between charge distributions}
\label{sec:distributions}
We consider the ERIs over Gaussian basis functions that arise in HF and DFT calculations of molecules
and solids: the four-center ERIs, the three- and two-center ERIs of DF, and their first and second
derivatives with respect to the nuclear coordinates. This subsection shows that all of them are
integrals of one form, between two Gaussian charge distributions, and describes how they are used.

The atomic-orbital (AO) basis functions $\phi_\mu$ are contracted
Gaussians, grouped into shells $a, b, c, d$ centered at $\mathbf{A}, \mathbf{B}, \mathbf{C}, \mathbf{D}$.
Shell $a$ has angular momentum $L_a$ and holds $N_a$ functions, which can be either Cartesian
($N_a = (L_a+1)(L_a+2)/2$) or spherical ($N_a = 2L_a+1$). In chemists' notation, the four-center
ERIs of a molecule are
\begin{equation}
  (\mu\nu|\lambda\sigma) = \iint \phi_\mu(\mathbf{r}_1)\,\phi_\nu(\mathbf{r}_1)\, r_{12}^{-1}\,
    \phi_\lambda(\mathbf{r}_2)\,\phi_\sigma(\mathbf{r}_2)\, \mathrm{d}\mathbf{r}_1\, \mathrm{d}\mathbf{r}_2,
  \label{eq:eri-mol}
\end{equation}
and are computed for shell quartets $(ab|cd)$. The $N_a N_b N_c N_d$ integrals of one shell quartet
form an {\em integral block}. In a solid,
the basis functions are repeated in every cell of the lattice; we write
$\phi_\mu^\mathbf{m}(\mathbf{r}) = \phi_\mu(\mathbf{r} - \mathbf{m})$ for the image of $\phi_\mu$ in the
cell at lattice translation $\mathbf{m}$. By translational symmetry, $\phi_\sigma$ can stay in the
reference cell (translation $\mathbf{0}$), and the other three functions are translated by
$\mathbf{m}$, $\mathbf{n}$, and $\boldsymbol{\ell}$, which gives
\begin{equation}
  (\mu_\mathbf{m}\nu_\mathbf{n}|\lambda_{\boldsymbol{\ell}}\sigma_\mathbf{0}) = \iint
    \phi_\mu^\mathbf{m}(\mathbf{r}_1)\,\phi_\nu^\mathbf{n}(\mathbf{r}_1)\, r_{12}^{-1}\,
    \phi_\lambda^{\boldsymbol{\ell}}(\mathbf{r}_2)\,\phi_\sigma^\mathbf{0}(\mathbf{r}_2)\,
    \mathrm{d}\mathbf{r}_1\, \mathrm{d}\mathbf{r}_2.
  \label{eq:eri-pbc}
\end{equation}
The Bloch function of $\phi_\mu$ at the $k$-point $\mathbf{k}$ is
$\phi_{\mu\mathbf{k}}(\mathbf{r}) = \sum_\mathbf{m} \mathrm{e}^{\mathrm{i}\mathbf{k}\cdot\mathbf{m}}\,
\phi_\mu^\mathbf{m}(\mathbf{r})$, so the integrals over Bloch functions are formally lattice sums of
Eq.~\eqref{eq:eri-pbc} with phase factors of the form
$\mathrm{e}^{\mathrm{i}\mathbf{k}\cdot\mathbf{m}}$.

In DF, the four-center ERIs are commonly approximated through three-center ERIs between an AO pair and an
auxiliary (fitting) function $\phi_Q$,
\begin{equation}
  (\mu\nu|Q) = \iint \phi_\mu(\mathbf{r}_1)\,\phi_\nu(\mathbf{r}_1)\, r_{12}^{-1}\,
    \phi_Q(\mathbf{r}_2)\, \mathrm{d}\mathbf{r}_1\, \mathrm{d}\mathbf{r}_2,
  \label{eq:eri-df}
\end{equation}
which are computed for shell triplets $(ab|Q)$, where $Q$ also denotes the auxiliary shell that
contains the function; the integral block of a shell triplet holds $N_a N_b N_Q$ integrals. DF expands each AO pair in the auxiliary functions. The expansion coefficients, which we call the
fit, solve a linear system whose matrix is the metric $\mathbf{V}$ of two-center ERIs, $V_{PQ} = (P|Q)$. In a solid, the three-center ERIs $(\mu_\mathbf{m}\nu_\mathbf{n}|Q_\mathbf{0})$
are defined as in Eq.~\eqref{eq:eri-pbc}: the auxiliary function stays in the reference cell, and the
two AOs are translated by $\mathbf{m}$ and $\mathbf{n}$. The two-center ERIs are
$(P_\mathbf{m}|Q_\mathbf{0})$.

Each side of Eqs.~\eqref{eq:eri-mol}--\eqref{eq:eri-df} is a Gaussian charge distribution in the
coordinates of one electron. It is a product of two basis functions, except on the auxiliary side of
Eq.~\eqref{eq:eri-df}, where it is a single function. With a bra distribution $\chi_p$ and a ket distribution $\chi_q$, all of these integrals have the form
\begin{equation}
  (\chi_p|g|\chi_q) = \iint \chi_p(\mathbf{r}_1)\, g(r_{12})\, \chi_q(\mathbf{r}_2)\,
    \mathrm{d}\mathbf{r}_1\, \mathrm{d}\mathbf{r}_2,
  \label{eq:dist-integral}
\end{equation}
or its derivatives with respect to the nuclear coordinates. The operator $g$ is the Coulomb operator
$r_{12}^{-1}$ or one of its range-separated parts. With the range-separation parameter $\omega$, the
short-range part is $\mathrm{erfc}(\omega r_{12})/r_{12}$ and the long-range part is
$\mathrm{erf}(\omega r_{12})/r_{12}$. We call the integrals with any of these operators ERIs; the operator
changes only the evaluator, defined in Section~\ref{sec:workloads}. In
Eq.~\eqref{eq:eri-mol}, the bra is the shell pair $\chi_{ab} = \phi_a\phi_b$ (the block of the $N_a N_b$
products $\chi_{\mu\nu} = \phi_\mu\phi_\nu$ with $\mu \in a$ and $\nu \in b$), and the ket is
$\chi_{cd}$. In Eq.~\eqref{eq:eri-pbc}, the distributions are lattice-image pairs,
$\chi_{ab}^{\mathbf{m}\mathbf{n}} = \phi_a^\mathbf{m}\phi_b^\mathbf{n}$ on the bra and
$\chi_{cd}^{\boldsymbol{\ell}\mathbf{0}} = \phi_c^{\boldsymbol{\ell}}\phi_d^\mathbf{0}$ on the ket. In
Eq.~\eqref{eq:eri-df}, the bra is $\chi_{ab}$ and the ket is the auxiliary shell itself
($\chi_q = \phi_Q$). In a solid, the bra is again the image pair $\chi_{ab}^{\mathbf{m}\mathbf{n}}$,
and the ket stays in the reference cell. In $(P|Q)$, both sides are auxiliary shells. In every case, an integral block holds the integrals between one bra distribution and one ket
distribution.

The integrals are rarely the final result. In an SCF calculation, the four-center ERIs enter through
the Coulomb and exchange matrices,
\begin{equation}
  J_{\mu\nu} = \sum_{\lambda\sigma} (\mu\nu|\lambda\sigma)\,D_{\lambda\sigma}, \qquad
  K_{\mu\lambda} = \sum_{\nu\sigma} (\mu\nu|\lambda\sigma)\,D_{\nu\sigma},
  \label{eq:jk}
\end{equation}
where $\mathbf{D}$ is the AO density matrix. The integrals can be computed once, stored, and contracted
with $\mathbf{D}$ in every iteration, but for $N_\mathrm{AO}$ basis functions the four-center tensor
has $N_\mathrm{AO}^4$ elements. A direct J/K build instead recomputes the integrals in every iteration
and adds the terms of each block to $\mathbf{J}$ and $\mathbf{K}$ as soon as the block is computed, so that the
tensor is never held in memory.
With DF, $\mathbf{J}$ and $\mathbf{K}$ are built from the three-center ERIs and the fit. The
three-center ERIs can be stored. When $\mathbf{J}$ alone is built, they can instead be contracted as
they are computed, so that the three-center tensor is never held in memory. This takes two passes
over the integrals, and the fit is computed between them.
Nuclear gradients and Hessians can be obtained by directly contracting the derivative integrals with
density matrices as well. We call the step that consumes the integrals the {\em epilogue}. It
either stores each integral block or contracts the block as soon as it is computed.

\subsection{The framework}
\label{sec:workloads}
The framework organizes the computation into {\em workloads}, such as the direct J/K build or the DF integral
build. Each workload has two {\em distribution lists}: $\mathcal{L}_\mathrm{bra}$ holds the bra
distributions and $\mathcal{L}_\mathrm{ket}$ the ket distributions. A workload evaluates
Eq.~\eqref{eq:dist-integral} for every {\em bra--ket tuple} $(p, q)$ in its {\em tuple space}
$\mathcal{T} \subseteq \mathcal{L}_\mathrm{bra} \times \mathcal{L}_\mathrm{ket}$. The tuple space
consists of the tuples that survive screening. The integrals of one tuple form one integral block (Section~\ref{sec:distributions}). A workload is thus specified
by three components: the two distribution lists; the {\em evaluator}, which fixes the operator $g$ and the
derivative order; and the epilogue. Every workload
therefore poses the same problem: given these three components, evaluate the integral block of every
tuple in $\mathcal{T}$ and pass each block to the epilogue.

The framework covers only two-electron integrals; one-electron integrals are outside its scope. In
periodic systems, each lattice image enters a distribution list as a separate entry, so the real-space
lattice sums of the periodic workloads become sums over tuples, which the epilogue accumulates.
The DF metric $\mathbf{V}$ is
computed as a workload, but its factorization and the solution for the fit are dense linear algebra
outside the framework; epilogues that need the fit take it as an input.

\begin{figure}[t]
  \centering
  \includegraphics{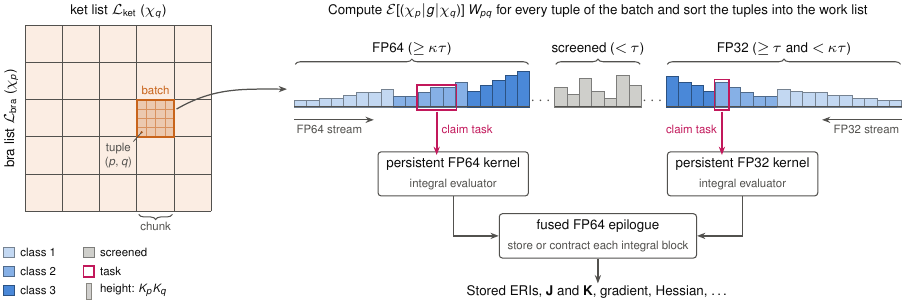}
  \caption{Schematic of the framework (Algorithm~\ref{alg:meta}) for one batch, highlighted on the
    left. The classes are angular-momentum classes; bar heights and numbers of tuples are
    illustrative. Here, $\tau > 0$ and $\kappa > 1$.}
  \label{fig:framework}
\end{figure}

Algorithm~\ref{alg:meta} gives the framework as pseudocode; all workloads share it. From the three
components, a screening threshold $\tau$, and a precision ratio $\kappa$, it computes the
distribution data and splits the two distribution lists into chunks. For each pair of a bra chunk and a
ket chunk, it estimates the contribution of every tuple, sorts the tuples into a work list, and
evaluates the work list with persistent thread blocks, which apply the epilogue to each integral block
(Figure~\ref{fig:framework}).
The paragraphs below describe
these steps in order.
The batching, the screening rule, the sort, and the execution are the same for every
workload. The integral estimator, the evaluator, and the epilogue are chosen for each
one, and the estimator also depends on the operator.
All steps run on the GPU, and the data passed between them stay in GPU memory.

\begin{algorithm}[t]
  \caption{The framework, shared by all workloads. $\mathcal{E}$ is the integral estimator, $W_{pq}$
    the weight set by the epilogue, and $K_p K_q$ the primitive count of a tuple. Comments name the
    paragraph of Section~\ref{sec:workloads} that describes each step.}
  \label{alg:meta}
  \small
  \begin{tabular}{@{}r@{\hspace{0.6em}}>{\raggedright\arraybackslash}p{0.72\linewidth}@{\hspace{0.8em}}l@{}}
    \multicolumn{3}{@{}p{\linewidth}@{}}{\textbf{Input:} distribution lists $\mathcal{L}_\mathrm{bra}$
      and $\mathcal{L}_\mathrm{ket}$; evaluator (operator $g$, derivative order); epilogue and its
      inputs (e.g., $\mathbf{D}$); screening threshold $\tau$; precision ratio $\kappa$} \\
    \multicolumn{3}{@{}p{\linewidth}@{}}{\textbf{Output:} the epilogue's output (e.g., stored integrals,
      $\mathbf{J}$ and $\mathbf{K}$, or gradient or Hessian contributions)} \\[2pt]
    1: & Compute the distribution data of $\mathcal{L}_\mathrm{bra}$ and $\mathcal{L}_\mathrm{ket}$ &
      $\triangleright$ distribution data \\
    2: & Split $\mathcal{L}_\mathrm{bra}$ and $\mathcal{L}_\mathrm{ket}$ into chunks &
      $\triangleright$ batches \\
    3: & \textbf{for all} batches (one bra chunk with one ket chunk) \textbf{do} & \\
    4: & \hspace{1em}Compute $\mathcal{E}[(\chi_p|g|\chi_q)]\, W_{pq}$ for every tuple $(p, q)$ of the
      batch & $\triangleright$ screening \\
    5: & \hspace{1em}Sort the tuples into the work list: FP64 at the front, screened in the middle, FP32 at the
      back; from each end inward, by class, then by increasing $K_p K_q$ & $\triangleright$ precision, work list \\
    6: & \hspace{1em}\textbf{for all} precisions and classes, launch a kernel; its thread blocks, in
      parallel, \textbf{do} & $\triangleright$ execution \\
    7: & \hspace{2em}\textbf{while} the next unprocessed tuple belongs to the class \textbf{do} & \\
    8: & \hspace{3em}Claim the next task from the work list & \\
    9: & \hspace{3em}Compute the integral blocks of the task & $\triangleright$ evaluator \\
    10: & \hspace{3em}Apply the epilogue to each block & $\triangleright$ epilogue \\
  \end{tabular}
\end{algorithm}

\paragraph{Distribution data.}
The workloads can share one evaluator interface because all distributions have the same structure. A
distribution $\chi_p$ is a sum of $K_p$ primitive distributions, and each primitive is a single
Gaussian with an exponent $\zeta$, a center $\mathbf{P}$, and a coefficient. On the ket side, the exponent is $\eta$ and
the center $\mathbf{Q}$. The {\em distribution data} of $\chi_p$ are these numbers for each of its
primitives, the angular momenta of its shells, and the inputs of the integral estimator used for
screening.

The two kinds of distribution differ only in how these data are obtained. For a shell pair
$\chi_{ab}$, shells $a$ and $b$ are contractions of $K_a$ and $K_b$ primitive Gaussians, so
$K_p = K_a K_b$. By the Gaussian product theorem, a pair of primitive Gaussians with exponents $\alpha$
and $\beta$ is a single Gaussian with exponent $\zeta = \alpha + \beta$ and center $\mathbf{P}$, times
a prefactor;\cite{Helgaker2000} the coefficient is this prefactor times the product of the two
contraction coefficients. The data also include $(L_a, L_b)$ and the vector $\mathbf{A} - \mathbf{B}$,
which the evaluator needs to resolve the pair into its two functions. For an auxiliary shell $Q$, each
primitive is already a single Gaussian, so $K_q = K_Q$. The data are $L_Q$ and the exponent, center,
and contraction coefficient of each primitive.
An entry of a distribution list is one shell pair or one auxiliary shell with these data.
The three- and two-center ERIs therefore need no special treatment. Pair indices ($p = ab$) appear below only where the individual functions matter: in the
evaluator, in the epilogue for $\mathbf{K}$, in derivatives, and for lattice images.
Shell pairs that cannot give a significant integral are left out of the lists. A pair is dropped when
an estimate that uses the pair alone is too small for the screening threshold $\tau$. Its
Cauchy--Schwarz factor $(\chi_p|g|\chi_p)^{1/2}$ is one such estimate.\cite{Haser1989}

Two properties of a tuple organize the computation. The first is its angular-momentum class, the
angular momenta of its shells: $(L_a, L_b, L_c, L_d)$ for a shell quartet, $(L_a, L_b, L_Q)$ for a
shell triplet, and $(L_P, L_Q)$ for a two-center ERI. The class fixes the size of the integral block
and the computation that produces it. The second is its primitive count. An integral block is
a sum over the $K_p K_q$ primitive tuples of its bra--ket tuple, $K_a K_b K_c K_d$ of them for a shell
quartet $(ab|cd)$. The primitive count $K_p K_q$ measures the cost of the block within its class.

\suppressfloats[t]

\paragraph{Batches and screening.}
Screening requires an estimate for every tuple of $\mathcal{L}_\mathrm{bra} \times \mathcal{L}_\mathrm{ket}$,
and holding the estimates of all tuples at once would take memory proportional to the product of the
two list lengths. The framework therefore splits each list into {\em chunks} and processes one {\em
batch} at a time, the tuples of one bra chunk with one ket chunk. The chunk size is a constant tuned for performance: a batch that is too small does not hold enough
tuples to keep the GPU busy, and a batch that is too large needs too much memory for its estimates and
sort keys and costs too much to sort. The tuple space $\mathcal{T}$ is thus never
formed as a whole: each batch screens its own tuples.

For each tuple of a batch, the {\em integral estimator} $\mathcal{E}[(\chi_p|g|\chi_q)]$ furnishes
an approximate value of the largest magnitude among the integrals of its block. It uses only the distribution data and the operator
$g$, and does not evaluate the integrals. The epilogue supplies a weight $W_{pq}$. The weight is 1
when the block is stored. When the block is contracted, the weight is the largest magnitude among the
coefficients that the block is contracted with; in the direct J/K build, these are density-matrix
elements. The product of these two quantities estimates the
largest contribution of the block to the output, and the tuple is screened out when
\begin{equation}
  \mathcal{E}[(\chi_p|g|\chi_q)]\, W_{pq} < \tau.
  \label{eq:screening}
\end{equation}
The estimator may differ between operators and between workloads; the framework fixes only what it
receives and what its value means.

The two lists are the same for the four-center and two-center ERIs. Because
$(\chi_p|g|\chi_q) = (\chi_q|g|\chi_p)$ in that case, only the tuples with $p \le q$ are computed. The batches
are enumerated only for a bra chunk that does not come after the ket chunk, and in a batch that pairs a
chunk with itself, the tuples with $p > q$ are marked as screened. The epilogue accounts for the blocks
that are left out. The three-center ERIs have no such symmetry between bra and ket.

\paragraph{Precision and work list.}
The estimate that screens a tuple also selects the precision in which it is evaluated. FP32 arithmetic
is substantially faster than FP64 arithmetic on GPUs.
The rounding error of a contribution computed in single precision (FP32) is proportional to its
magnitude, so a small contribution loses little absolute accuracy in FP32. A surviving tuple is therefore
evaluated in FP32 when $\mathcal{E}[(\chi_p|g|\chi_q)]\, W_{pq} < \kappa\tau$ and in double precision
(FP64) otherwise. The precision threshold $\kappa\tau$ is a fixed multiple of the screening threshold,
with a ratio $\kappa > 1$ chosen so that the FP32 error of a contribution below $\kappa\tau$ stays
small compared with $\tau$. Only the evaluation of the integral block is in FP32, with its
intermediates in registers and shared memory; the epilogue always accumulates the output in FP64.

The tuples of a batch thus fall into three groups: FP64, FP32, and screened. They are sorted on the GPU
into a {\em work list}, with the FP64 tuples at the front, the screened tuples in the middle, and the
FP32 tuples at the back. Each precision then has its tuples at one end of the list, and screening needs
no separate step that removes tuples. Within each precision, the tuples are ordered from that precision's
end of the list inward. They are sorted by angular-momentum class first and by increasing primitive
count $K_p K_q$ within a class. The tuples of one precision
and one class are therefore contiguous in the work list, and neighboring tuples have similar primitive
counts.

\paragraph{Execution.}
Two CUDA streams process the work list, one for each precision: the FP64 stream starts at the front of
the list and moves toward the back, and the FP32 stream starts at the back and moves toward the front.
Each stream launches one kernel per angular-momentum class, in the order in which it meets the classes. The thread blocks of a kernel are persistent:
a block does not end after a fixed amount of work but keeps taking tuples until those of its class are
exhausted. The blocks of a stream share the index of its next unprocessed tuple. A block
claims the next few tuples, which form a {\em task}, by adding their number to this index with an
atomic operation (an operation that the GPU carries out as one indivisible step), so two blocks
never claim the same tuples. The
number of tuples in a task depends on their primitive counts and on the size of their integral blocks.
Within a
task, the threads of the block share the primitive tuples evenly, and each thread evaluates one
primitive tuple at a time.

A thread block checks the class of each tuple it has claimed. A claim can reach past the last tuple of
the kernel's class into the next class or into the screened tuples. The block then evaluates the tuples
of its own class, moves the shared index back to the class boundary, and exits. Because the work list
is sorted, all tuples of its class have been claimed at that point. The kernel of the next class continues from the
boundary. A kernel whose class has no tuples in the batch exits
at its first claim. The host can therefore launch every kernel for every batch without knowing how many
tuples each class holds. It reads no count and no offset back from the GPU, so the pipeline needs no
synchronization between host and device.

\paragraph{Evaluator.}
The evaluator computes the integral blocks of a task from the distribution data of its tuples. Each
kernel is specialized for one angular-momentum class and one precision, so the sizes of the integral
block and of the intermediates are fixed when the kernel is compiled. The framework does not depend on
the integral algorithm inside the evaluator: any algorithm that computes the integral block from the
distribution data can be used. The block stays in registers until the epilogue consumes it; a block
too large for the registers is held in shared memory instead.

The energy gradients need the first derivatives of the integrals, and Hessians need the second
derivatives. These derivative integrals have the same form: differentiating a Gaussian with respect to its center gives a combination
of Gaussians with the angular momentum raised and lowered by one, and a second derivative shifts it by
up to two on one function or by one on each of two functions.\cite{Helgaker2000}
The evaluator is therefore unchanged apart from the shifted angular momentum, and translational
invariance removes the derivatives with respect to one center.

\paragraph{Epilogue.}
The epilogue consumes each integral block in the thread block that computed it. If the basis functions
are spherical, the block is first transformed from Cartesian to spherical functions.
A storing epilogue then writes the block to its place in the output tensor in global memory. A
contracting epilogue contracts the block with its coefficients and adds the results to the output in
global memory, so the block itself is never written there. Several thread blocks can
concurrently update the same output element. Each addition is therefore an
atomic operation, so that no update is lost.

The Coulomb matrix fits the picture of charge distributions exactly: in
$J_{\mu\nu} = \sum_{\lambda\sigma} (\mu\nu|\lambda\sigma)\,D_{\lambda\sigma}$, each bra distribution
$\chi_{\mu\nu}$ interacts with the electron density $\sum_{\lambda\sigma} D_{\lambda\sigma}
\chi_{\lambda\sigma}$. The exchange matrix couples one function of the bra with one of the ket. Its
epilogue and the weight $W_{pq}$ of its screening therefore work with the individual functions of each
distribution.

\paragraph{Advantages of the design.}
This design has several advantages. First, the path from the distribution lists to the output is
GPU-native: the estimates, the sort, the evaluation, and the epilogue all run on the GPU, and no step
synchronizes with the host or copies data back to it. The host only enumerates the batches and launches
the kernels, so it does not limit the throughput of the GPU.
Second, the computation is mixed-precision, which moves part of the work to faster arithmetic. On most
GPU architectures, the single-precision throughput is well above that of double precision,
and FP32 intermediates take half the space in registers and shared memory.
Third, the memory that the scheduling needs is bounded by the batch size and does not grow with the
system. Fourth, the sort gives each kernel a contiguous run of tuples of one class with similar
primitive counts, and the persistent thread blocks claim tasks from it as they become free, so the work
is balanced among the blocks without a schedule computed in advance.

\subsection{Multi-GPU extension}
\label{sec:multigpu}
On several GPUs, the batches of Section~\ref{sec:workloads} are the units that are distributed. Each
batch is assigned to one GPU. Each GPU is driven by its own host process and runs
Algorithm~\ref{alg:meta} over the batches assigned to it. What the assignment should achieve depends
on the epilogue. A storing epilogue is limited by
memory, because the stored integrals, such as the four-center ERI tensor, can exceed the memory of one GPU. The stored tensor is therefore
distributed over the GPUs, and the assignment should keep the largest memory use of any GPU as small as
possible. A contracting epilogue is not limited by memory, and the assignment should keep the longest
run time of any GPU as small as possible. An epilogue whose output couples the batches is an
exception, described below: there, the assignment balances parts of the output instead.

Both goals lead to the same scheduling problem. Each batch has a cost: the memory that its
stored integral blocks take, or the time that its evaluation takes. The batches are
to be assigned to the $N$ GPUs so that the largest total cost on one GPU, $C_\mathrm{max}$,
is as small as possible. We assume identical GPUs, so this is the problem of scheduling jobs on
identical parallel machines. We use
the longest-processing-time-first (LPT) rule: the batches are taken in order of
decreasing cost, and each is assigned to the GPU whose total cost so far is the smallest. If
$C_\mathrm{max}^{*}$ is the largest total cost on one GPU in the best possible assignment, the LPT rule
guarantees\cite{Graham1969}
\begin{equation}
  C_\mathrm{max} \le \left( \frac{4}{3} - \frac{1}{3 N} \right) C_\mathrm{max}^{*}.
  \label{eq:lpt}
\end{equation}
Here $C_\mathrm{max}^{*}$ is not the total cost divided by $N$: a batch cannot be split, so
the best possible assignment is in general less balanced than that. Constraint programming and
mixed-integer programming can find the best assignment exactly, but in our tests the simple LPT rule
turns out to work well.

The rule needs as input the cost of every batch before any batch is evaluated. Every GPU therefore first screens
and sorts every batch without evaluating it. Its host then reads back the number of surviving tuples of
each batch in each angular-momentum class and precision. This readback is specific to multi-GPU runs;
on a single GPU, no data are copied from the GPU to the host (Section~\ref{sec:workloads}). The pass is repeated
on every GPU, but screening and sorting are cheap in comparison to the evaluation.
For a storing epilogue, these numbers give the
memory that the batch needs exactly, since the class fixes the size of the integral block. For a
contracting epilogue, the evaluation time of a batch is not known in advance. For each angular-momentum class and
precision, the number of surviving tuples is multiplied by an average time per tuple for that class and
precision, and the estimate is the sum of these products.
These average times are a fixed set of parameters, measured beforehand.
The guarantee of Eq.~\eqref{eq:lpt} then holds for the estimated times, not for the measured ones.
The LPT assignment itself needs no communication, as every GPU obtains the same costs by itself and
subsequently computes the assignment from them. The LPT rule is deterministic once ties are broken, and we break them
in favor of the GPU with the smallest index. All GPUs therefore arrive at the same assignment without
exchanging messages.

Some epilogues store a transformed tensor in which every element depends on the integral blocks of
many batches, as the fit of DF does. Parts of the output, not batches, are then the units that the
assignment balances, since the goal is the memory of the stored tensor. Each batch is still assigned to
exactly one GPU, which evaluates it and holds its integral blocks, so no integral is evaluated twice.
During the transformation, each GPU
receives from the other GPUs the integral blocks that its part of the output needs. The integral
blocks are exchanged only while the tensor is built. The contractions that follow need no such
exchange, so its cost is acceptable.

The remaining communication combines the outputs. With a contracting epilogue, the outputs of the GPUs
(for example, $\mathbf{J}$ and $\mathbf{K}$) are reduced once per build, which means that they are
summed over the GPUs. With a storing epilogue, the stored tensor stays distributed. Whenever the tensor
is contracted later, the coefficients of the contraction (for example, the density matrix) are sent to
every GPU. Each GPU contracts the part of the tensor it holds, and the results are reduced in the
same way.
The communication is thus minimal: in every contraction, the GPUs exchange only its inputs and its
outputs, which any distributed computation of these outputs must combine. Integral blocks pass between
GPUs only in the one-time build of a transformed tensor described above.

\section{Applications and benchmarks}
\label{sec:applications}

In this section, the aforedescribed framework is employed in the
integral computations relevant to the HF approach applied to molecules and
solids, and its performance is compared with that of the previously published
CPU and GPU codes. For molecules, we evaluate two ways of building
$\mathbf{J}$ and $\mathbf{K}$. The direct J/K build contracts the four-center ERIs with the density
matrix as they are computed. DF computes and stores the three-center ERIs and the metric and builds
$\mathbf{J}$ and $\mathbf{K}$ from them. With DF, we also evaluate the two-electron parts of the
nuclear gradient and of the Hessian without the orbital response. Computation of these quantities
requires the first and second derivatives of the DF integrals. For
solids, we evaluate range-separated Gaussian density fitting (RSGDF),\cite{Ye2021} which splits the
Coulomb operator into a short-range part and a long-range part. The three-center ERIs and the metric
of the short-range part are summed over lattice images in real space, and the long-range part is
treated in reciprocal space. The direct J/K build and DF
also run on several GPUs, and the direct J/K build drives complete SCF calculations.
Section~\ref{sec:implementation} describes the implementation and the computational details.
Section~\ref{sec:accuracy} examines the accuracy of mixed precision.
Sections~\ref{sec:molecular-jk}, \ref{sec:df-derivatives}, and \ref{sec:periodic} cover the
molecular J/K builds, the DF gradients and Hessians, and the periodic RSGDF build, respectively.
Section~\ref{sec:mg-scaling} reports the runs on several GPUs, and Section~\ref{sec:end-to-end}
reports the complete SCF calculations and the geometry optimizations. Section~\ref{sec:hardware} repeats the direct J/K comparison
on two other GPUs.

\subsection{Implementation and computational details}
\label{sec:implementation}

Table~\ref{tab:workloads} lists the workloads that we benchmark, each specified by the three
components of Section~\ref{sec:workloads}: the distribution lists, the evaluator, and the epilogue.
All of them run through Algorithm~\ref{alg:meta}. They differ only in these components and
in the integral estimator used for screening, which the table names for each workload. The subsections
named in the table define each workload in more detail and report its results.
Steps that do not involve Algorithm~\ref{alg:meta}, namely the factorization of the DF metric and the solution
for the fit, the contraction of a stored DF tensor into $\mathbf{J}$ and $\mathbf{K}$, and the
long-range part of RSGDF, are not listed.

\begin{table}
  \caption{Workloads Benchmarked in This Work}
  \label{tab:workloads}
  \centering
  \footnotesize
  \setlength{\tabcolsep}{4pt}
  \renewcommand{\arraystretch}{1.1}
  \begin{tabular}{@{}>{\raggedright\arraybackslash}p{2.3cm}
                    >{\raggedright\arraybackslash}p{2.3cm}
                    >{\raggedright\arraybackslash}p{2.3cm}
                    c l >{\centering\arraybackslash}p{1.35cm}
                    >{\raggedright\arraybackslash}p{2.3cm}
                    >{\raggedright\arraybackslash}p{1.15cm}@{}}
  \hline
  Workload & Bra list & Ket list & Operator $g$ & Estimator\textsuperscript{\emph{a}} & Derivative order & Epilogue & Section \\
  \hline
  Direct J/K & Shell pairs $ab$ & Shell pairs $cd$ & $r_{12}^{-1}$ & Schwarz & 0
    & Contract with a density matrix into $\mathbf{J}$ and $\mathbf{K}$
    & \ref{sec:accuracy}, \ref{sec:molecular-jk}, \ref{sec:mg-scaling}, \ref{sec:end-to-end} \\
  DF 3-center ERIs & Shell pairs $ab$ & Auxiliary shells $Q$ & $r_{12}^{-1}$ & HSV\cite{Hollman2015} & 0
    & Store $(ab|Q)$ & \ref{sec:molecular-jk}, \ref{sec:mg-scaling} \\
  DF metric & Auxiliary shells $P$ & Auxiliary shells $Q$ & $r_{12}^{-1}$ & Schwarz
    & 0 & Store $\mathbf{V}$ & \ref{sec:molecular-jk}, \ref{sec:mg-scaling} \\
  DF gradient & Shell pairs $ab$ / auxiliary shells $P$ & Auxiliary shells $Q$ & $r_{12}^{-1}$ & HSV\cite{Hollman2015} & 1
    & Contract into $\mathbf{g}$\textsuperscript{\emph{b}} & \ref{sec:df-derivatives} \\
  DF Hessian & Shell pairs $ab$ / auxiliary shells $P$ & Auxiliary shells $Q$ & $r_{12}^{-1}$ & HSV\cite{Hollman2015} & 2
    & Contract into $\mathbf{H}$\textsuperscript{\emph{b}} & \ref{sec:df-derivatives} \\
  RSGDF 3-center ERIs (short range) & Image pairs $\chi_{ab}^{\mathbf{m}\mathbf{n}}$ & Auxiliary
    shells $Q$ in the reference cell & $\dfrac{\mathrm{erfc}(\omega r_{12})}{r_{12}}$ & ME\cite{Ye2021b} & 0
    & Fold into the Born--von K\'arm\'an supercell\textsuperscript{\emph{c}}
    & \ref{sec:periodic} \\
  RSGDF metric (short range) & Images $\phi_P^\mathbf{m}$ of auxiliary shells & Auxiliary shells $Q$
    in the reference cell & $\dfrac{\mathrm{erfc}(\omega r_{12})}{r_{12}}$ & $O_l v_l$\cite{Ye2021b} & 0
    & Fold into the Born--von K\'arm\'an supercell\textsuperscript{\emph{c}}
    & \ref{sec:periodic} \\
  \hline
  \end{tabular}

  \vspace{4pt}\raggedright\footnotesize
  \textsuperscript{\emph{a}}The estimator employed in the ERI screening; Schwarz stands for
  the Schwarz inequality.
  \textsuperscript{\emph{b}}The coefficients of the contraction are given in
  Section~\ref{sec:df-derivatives}.
  \textsuperscript{\emph{c}}The Bloch phases of the $k$-point pairs are applied afterward, outside
  the framework.
\end{table}

We implemented the framework in GBra, our in-house integral package for GPUs.
Algorithm~\ref{alg:meta} and its evaluators are implemented as CUDA kernels. The framework accepts any integral algorithm in the evaluator,
such as the McMurchie--Davidson,\cite{McMurchie1978}
Obara--Saika,\cite{Obara1986} or Head-Gordon--Pople\cite{HeadGordon1988} method; in all our
experiments, the evaluators use Rys quadrature.\cite{Dupuis1976,Rys1983}
The other parts of GBra are the preparation of the geometry and basis-set data, standard linear
algebra such as the factorization of the DF metric and the linear solves for the fit, and the
long-range part of RSGDF. They are written in JAX,\cite{JAX2018} which runs array computations
natively on the GPU.
The CUDA kernels are called from JAX through its foreign function interface. GBra uses chunks of
4096 distributions, the size that gave the best performance on the A100 GPU. On several GPUs, GBra
runs one MPI process per GPU, and the processes communicate through mpi4jax,\cite{Hafner2021} which
passes JAX arrays to MPI from compiled JAX code.

We compare GBra with two CPU codes and two GPU codes. The CPU codes are PySCF (version
2.10.0)\cite{Sun2026,Sun2015} and Psi4 (version 1.11),\cite{Smith2020} and the GPU codes are GPU4PySCF
(version 1.9.2)\cite{Li2025,Wu2025} and cuEST (version 0.3.0).\cite{cuEST}
Unless stated otherwise, all experiments ran on one node with one NVIDIA A100 GPU (80~GB) and two
AMD EPYC 7643 CPUs (96 cores in total, all used by PySCF and Psi4).

\subsection{Mixed precision and accuracy}
\label{sec:accuracy}

This subsection discusses how mixed precision affects the accuracy and the performance of an integral
build, and the precision ratio $\kappa$ of Section~\ref{sec:workloads} is determined. The ratio
governs how many tuples are evaluated in FP32: a larger $\kappa$ makes a build faster but adds
rounding error to its output. GBra uses one value of $\kappa$ for all workloads. We determine it
before the timing benchmarks in a pilot study on the direct J/K build. This build evaluates the four-center ERIs over the
shell quartets that pass screening and contracts each integral block with the density matrix into
$\mathbf{J}$ and $\mathbf{K}$ as soon as it is computed; we describe it
in detail and compare its timings with those of other codes in Section~\ref{sec:molecular-jk}. Its output can be compared element by element with an FP64 build and with another code.

\begin{figure}
  \centering
  \includegraphics{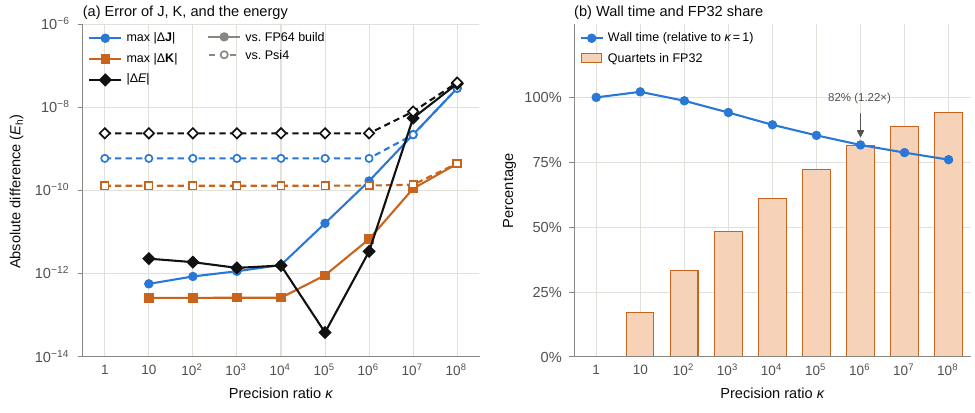}
  \caption{Accuracy and wall time of the mixed-precision direct J/K build of GBra as a function of
    the precision ratio $\kappa$, for the
    (C\textsubscript{6}H\textsubscript{6})\textsubscript{10} cluster, def2-TZVP basis,
    screening threshold $\tau = 10^{-13}$. (a) Largest absolute element differences of $\mathbf{J}$
    and $\mathbf{K}$, and absolute difference of the energy
    $\mathrm{tr}[\mathbf{D}(\mathbf{J} - \frac{1}{2}\mathbf{K})]$, from the FP64 build
    ($\kappa = 1$) and from Psi4. (b) Line: median wall time over three builds, as a percentage of
    that of the FP64 build; the label gives the value at $\kappa = 10^{6}$ and the speedup over the
    FP64 build. Bars: share of the quartets that pass screening and are evaluated in FP32.}
  \label{fig:jk-accuracy}
\end{figure}

Figure~\ref{fig:jk-accuracy} shows how $\kappa$ affects the accuracy and the wall time of the direct
J/K build. The test system is the (C\textsubscript{6}H\textsubscript{6})\textsubscript{10} cluster. It is
the largest of the benzene clusters (C\textsubscript{6}H\textsubscript{6})\textsubscript{\textit{n}} with
$n = 1$--10 that we use for the molecular benchmarks. We cut these clusters from the benzene
crystal:\cite{Nayak2010} each cluster consists of the $n$ molecules whose centers are closest to the
origin of the unit cell. The build uses the def2-TZVP basis\cite{Weigend2005} and the screening threshold $\tau = 10^{-13}$, and $\kappa$ ranges from 1
(FP64 only) to $10^{8}$. As $\kappa$ grows, more quartets are evaluated in FP32: the build becomes faster, and its
errors against the FP64 build grow roughly in proportion to $\kappa$ above $\kappa = 10^{4}$.
The energy difference drops at $\kappa = 10^{5}$ because of error cancellation. It is a sum of the
errors of all elements of $\mathbf{J}$ and $\mathbf{K}$, each weighted by an element of the density
matrix, so errors of opposite signs cancel in it.
Up to $\kappa = 10^{6}$, these errors are smaller than the difference between GBra and Psi4, so the
differences of $\mathbf{J}$, $\mathbf{K}$, and the energy from Psi4 remain those of the FP64 build; at
$\kappa = 10^{7}$, the differences of $\mathbf{J}$ and the energy from Psi4 grow. GBra therefore uses
$\kappa = 10^{6}$ for all workloads, where the largest deviation between the elements of
$\mathbf{J}$ computed with full and mixed precision is $1.7 \times 10^{-10}~E_\mathrm{h}$. The speedup is not a criterion because it depends on the
hardware: the share of the quartets evaluated in FP32 depends only on the calculation, but what that
share gains depends on the ratio of FP32 to FP64 throughput of the GPU. On the A100, the build at $\kappa = 10^{6}$ is $1.22\times$ faster than the FP64 build; other GPUs will
give different speedups, although we expect the same trend with $\kappa$.

\subsection{Molecular J/K: direct four-center build and density fitting}
\label{sec:molecular-jk}

The direct J/K build evaluates the four-center ERIs of
Eq.~\eqref{eq:eri-mol} with the same list of shell pairs on both sides, so only the quartets with
$p \le q$ are computed. Its epilogue contracts each integral block with
the density matrix into $\mathbf{J}$ and $\mathbf{K}$ by Eq.~\eqref{eq:jk}. Because only symmetry-unique
quartets are computed, the epilogue adds each integral to every element of
$\mathbf{J}$ and $\mathbf{K}$ that the omitted quartets would update; for example, it adds
$(\mu\nu|\lambda\sigma)\,D_{\mu\nu}$ to $J_{\lambda\sigma}$ as well as
$(\mu\nu|\lambda\sigma)\,D_{\lambda\sigma}$ to $J_{\mu\nu}$. Thread blocks that run at the same
time can update the same element, so GBra makes these additions in FP64 with the atomic addition of
CUDA (\texttt{atomicAdd}).
The weight $W_{pq}$ in
Eq.~\eqref{eq:screening} is the largest magnitude among all the density-matrix elements that the
block is contracted with for $\mathbf{J}$ and $\mathbf{K}$ together. A quartet is therefore screened
out only when its estimated contributions to both matrices are below $\tau$.

The DF integral build consists of two workloads listed in Table~\ref{tab:workloads}. The first computes the
three-center ERIs $(ab|Q)$ of Eq.~\eqref{eq:eri-df} between the list of shell pairs and the list of
auxiliary shells. The second computes the metric $\mathbf{V}$ between the list of auxiliary shells and
itself, so only the tuples with $P \le Q$ are needed. Both
epilogues store the integral blocks, so $W_{pq} = 1$ and a tuple is screened by its estimated
integrals alone. Outside the framework, the metric is factorized,
$\mathbf{V} = \mathbf{L}\mathbf{L}^\mathrm{T}$, and the fitted tensor
\begin{equation}
  B^{P}_{\mu\nu} = \sum_{Q} (\mathbf{L}^{-1})_{PQ}\, (\mu\nu|Q)
  \label{eq:df-fit}
\end{equation}
gives the approximation $(\mu\nu|\lambda\sigma) \approx \sum_{P} B^{P}_{\mu\nu} B^{P}_{\lambda\sigma}$,
from which $\mathbf{J}$ and $\mathbf{K}$ are built in every SCF
iteration.\cite{Whitten1973,Dunlap1979,Vahtras1993,Weigend2002} The DF build that we time covers the
three-center ERIs, the metric, and its factorization.

All benchmarks in this subsection use the benzene clusters
(C\textsubscript{6}H\textsubscript{6})\textsubscript{\textit{n}} of Section~\ref{sec:accuracy} with $n = 1$--10 (i.e., 12--120 atoms).
The direct build uses the def2-TZVP basis, and
every code builds $\mathbf{J}$ and $\mathbf{K}$ from the same random density matrix. DF
uses the smaller def2-SVP basis with the def2-universal-JKFIT auxiliary basis:\cite{Weigend2008} with def2-TZVP, the three-center ERI tensor of the
largest cluster does not fit in the 80~GB memory of one GPU (Section~\ref{sec:mg-scaling} removes
this limit by distributing the tensor over several GPUs). Each wall time is the median of five
builds after one warm-up call.

\begin{figure}
  \centering
  \includegraphics{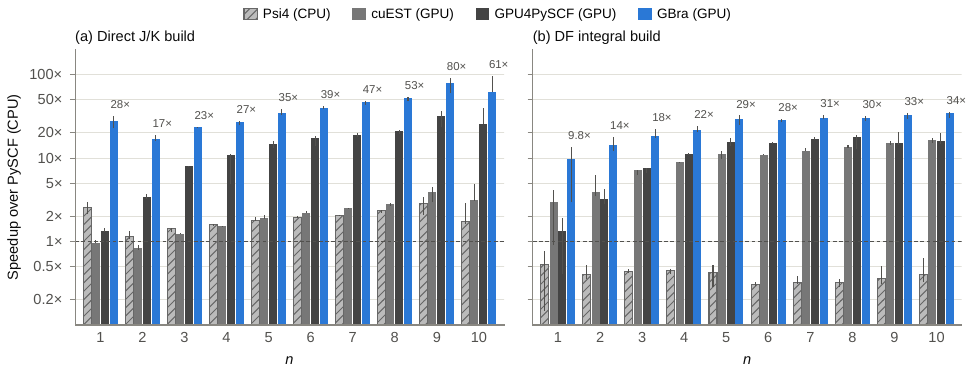}
  \caption{Speedup over PySCF (CPU) for benzene clusters
    (C\textsubscript{6}H\textsubscript{6})\textsubscript{\textit{n}}.
    (a) Direct J/K build, def2-TZVP basis. (b) Integral build for density
    fitting (DF), def2-SVP basis with the def2-universal-JKFIT auxiliary basis. Bars: median PySCF wall time divided by the median
    wall time of each code over five repetitions. Dashed line: PySCF (1$\times$); bars ending below it are slower than PySCF.}
  \label{fig:jk-speedup}
\end{figure}

In the direct J/K build (Figure~\ref{fig:jk-speedup}a), GBra is the fastest code for every
cluster. Its speedup over the CPU codes grows with the size of the cluster; for $n = 10$, the build
takes 12.3~s, $61\times$ faster than PySCF. GPU4PySCF comes closest: GBra's margin over it is large
for the smallest clusters and levels off at about $2.4\times$ from $n = 4$ on. In the DF build
(Figure~\ref{fig:jk-speedup}b), GBra is again the fastest code for every cluster, with 0.92~s for
$n = 10$, $34\times$ faster than PySCF.

\begin{table}[!t]
  \caption{The Wall Times (ms) of the Direct J/K and DF Integral Builds of Benzene for Different Basis Sets}
  \label{tab:jk-basis}
  \centering
  \scriptsize
  \setlength{\tabcolsep}{2.5pt}
  \renewcommand{\arraystretch}{1.1}
  \begin{tabular}{@{}l*{10}{c}@{}}
    \hline
    Basis set & 6-31G & 6-31G* & 6-31G** & cc-pVDZ & cc-pVTZ & cc-pVQZ & def2-SVP & def2-TZVP & def2-TZVPP & def2-QZVP \\
    Auxiliary basis\textsuperscript{\emph{a}} & DZ & DZ & DZ & DZ & TZ & QZ & UNI & UNI & UNI & UNI \\
    ($N_\mathrm{AO}/N_\mathrm{aux}$)\textsuperscript{\emph{b}} & (66/558) & (96/558) & (114/558) & (114/558) & (264/654) & (510/942) & (114/558) & (222/558) & (270/558) & (522/558) \\
    \hline
    \emph{Direct J/K build} \\
    PySCF & 711 & 782 & 843 & 696 & 1165 & 3676 & 585 & 1247 & 1532 & 4354 \\
    Psi4 & 84.8 & 114 & 112 & 469 & 1372 & 9348 & 94.2 & 435 & 626 & 5407 \\
    cuEST & 43.3 & 169 & 199 & 491 & 3506 & 21502 & 149 & 1348 & 1596 & 13253 \\
    GPU4PySCF & 186 & 339 & 337 & 186 & 382 & 2000 & 350 & 938 & 965 & 3098 \\
    GBra & 8.32 & 10.6 & 11.2 & 17.7 & 85.1 & 1032 & 11.1 & 49.0 & 67.2 & 1102 \\
    \hline
    \emph{DF integral build} \\
    PySCF & 45.7 & 62.3 & 61.4 & 70.2 & 161 & 681 & 63.7 & 118 & 136 & 426 \\
    Psi4 & 151 & 179 & 173 & 321 & 694 & 2766 & 207 & 369 & 396 & 1319 \\
    cuEST & 16.3 & 20.5 & 21.3 & 23.2 & 57.8 & 247 & 26.7 & 44.7 & 55.6 & 134 \\
    GPU4PySCF & 42.8 & 50.8 & 53.0 & 70.7 & 95.7 & 189 & 57.5 & 88.8 & 92.0 & 133 \\
    GBra & 4.96 & 5.46 & 5.67 & 7.03 & 14.9 & 52.9 & 8.46 & 11.1 & 13.0 & 29.9 \\
    \hline
  \end{tabular}

  \vspace{4pt}\raggedright\scriptsize
  \textsuperscript{\emph{a}}Used in the DF integral build. DZ, TZ, QZ: cc-pVDZ-JKFIT,
  cc-pVTZ-JKFIT, cc-pVQZ-JKFIT; UNI: def2-universal-JKFIT.
  \textsuperscript{\emph{b}}$N_\mathrm{AO}$ and $N_\mathrm{aux}$ are the numbers of AO basis
  functions and auxiliary functions.
\end{table}

Results for the single molecule ($n = 1$) computed with basis sets ranging from 6-31G to
quadruple-zeta sets with $g$ functions are compiled in Table~\ref{tab:jk-basis} (note that for DF, each
basis set is paired with a JK-fitting auxiliary basis).\cite{Weigend2002,Weigend2008} The basis sets belong to the
Pople,\cite{Hehre1972,Hariharan1973} correlation-consistent,\cite{Dunning1989} and
def2\cite{Weigend2005} families. In the direct build, GBra is the fastest code for every basis set and is up to $11\times$
faster than the fastest previously published code. The performance gains over GPU4PySCF are
smaller for the two sets with $g$ functions, where they amount to $1.9\times$ and $2.8\times$ for cc-pVQZ
and def2-QZVP, respectively.
With $g$ functions, the four-center evaluator is limited by the registers of each thread and the shared memory of each thread block: the integral
block of a shell quartet and the intermediates of its evaluation grow steeply with the angular
momenta of its four shells, and the more registers and shared memory they occupy, the fewer threads
the GPU can run at the same time. A three-center integral has one shell less, so its block and
intermediates are smaller and need less of both resources. In the DF build, the margin therefore
hardly depends on the basis set: GBra is 3--4$\times$ faster than the fastest other code for every
basis set, including those with $g$ functions.

\subsection{DF gradients and Hessians}
\label{sec:df-derivatives}

Let
$E_\mathrm{ee} = \frac{1}{2}\mathrm{tr}(\mathbf{D}\mathbf{J}) - \frac{1}{4}\mathrm{tr}(\mathbf{D}\mathbf{K})$
be the RHF two-electron energy, where $\mathbf{J}$ and $\mathbf{K}$ are built with DF. We
differentiate it with respect to the nuclear coordinates with the density matrix held fixed and
evaluate the derivatives at the self-consistent density. This gives the two-electron part of the
energy gradient $\mathbf{g}$. For the Hessian $\mathbf{H}$, it gives the two-electron part without
the orbital response.
We write a superscript
$x$ or $y$ for the derivative with respect to a nuclear coordinate. The gradient is
\begin{equation}
  \frac{\partial E_\mathrm{ee}}{\partial x} = \sum_{\mu\nu Q} \Gamma^{Q}_{\mu\nu}\,(\mu\nu|Q)^{x}
    + \sum_{PQ} \Gamma_{PQ}\,(P|Q)^{x},
  \label{eq:df-grad}
\end{equation}
where the coefficients are formed from $\mathbf{D}$ and the fit
$\bar{B}^{Q}_{\mu\nu} = \sum_{P} (\mathbf{V}^{-1})_{QP}\,(\mu\nu|P)$, with $\bar{\mathbf{B}}^{Q}$ being the
matrix of its elements for one $Q$:
\begin{equation}
  \Gamma^{Q}_{\mu\nu} = D_{\mu\nu}\,\mathrm{tr}(\mathbf{D}\bar{\mathbf{B}}^{Q})
    - \frac{1}{2}(\mathbf{D}\bar{\mathbf{B}}^{Q}\mathbf{D})_{\mu\nu}, \qquad
  \Gamma_{PQ} = -\frac{1}{2}\,\mathrm{tr}(\mathbf{D}\bar{\mathbf{B}}^{P})\,
    \mathrm{tr}(\mathbf{D}\bar{\mathbf{B}}^{Q})
    + \frac{1}{4}\,\mathrm{tr}(\bar{\mathbf{B}}^{P}\mathbf{D}\bar{\mathbf{B}}^{Q}\mathbf{D}).
  \label{eq:df-gamma}
\end{equation}
The fit and the coefficients involve dense linear algebra, computed outside the
framework.\cite{Bostrom2013} The DF gradient workload of the three-center ERIs (resp.\ the metric)
has the same distribution lists as in the DF integral build, but its evaluator computes first
derivatives, so it works with the angular momentum
of the differentiated functions raised by one (the terms lowered by one are intermediates of the Rys
recurrence that computes the raised terms).
Its epilogue contracts the derivative integrals of each shell triplet (resp.\ pair) with
$\Gamma^{Q}_{\mu\nu}$ (resp.\ $\Gamma_{PQ}$) and adds the result to the components of $\mathbf{g}$
of the atoms that carry its shells, and the weight $W_{pq}$ in
Eq.~\eqref{eq:screening} is the largest $|\Gamma^{Q}_{\mu\nu}|$ (resp.\ $|\Gamma_{PQ}|$) in the block.

The second derivative of $E_\mathrm{ee}$ with the density matrix held fixed is\cite{Bykov2015}
\begin{equation}
  \frac{\partial^2 E_\mathrm{ee}}{\partial x\,\partial y}
    = \sum_{\mu\nu Q} \Gamma^{Q}_{\mu\nu}\,(\mu\nu|Q)^{xy} + \sum_{PQ} \Gamma_{PQ}\,(P|Q)^{xy}
    + (\boldsymbol{\xi}^{x}_{J})^\mathrm{T}\,\mathbf{V}^{-1}\boldsymbol{\xi}^{y}_{J}
    - 2\sum_{ij} (\boldsymbol{\xi}^{x}_{ij})^\mathrm{T}\,\mathbf{V}^{-1}\boldsymbol{\xi}^{y}_{ij}.
  \label{eq:df-hess}
\end{equation}
The first two terms are the direct terms, which contract the second derivatives of the integrals with
the coefficients of Eq.~\eqref{eq:df-gamma}. The last two are the cross terms, which arise because the
fit changes with the nuclear positions (the auxiliary-basis response). They combine vectors over the
auxiliary functions that are built from the first derivatives, one for the Coulomb energy and one
for each pair of occupied orbitals $i, j$ in the exchange energy:
\begin{equation}
  \xi^{x}_{J,P} = \sum_{\mu\nu} D_{\mu\nu}\Bigl[(\mu\nu|P)^{x}
    - \sum_{Q} (P|Q)^{x}\,\bar{B}^{Q}_{\mu\nu}\Bigr], \qquad
  \xi^{x}_{ij,P} = \sum_{\mu\nu} C_{\mu i} C_{\nu j}\Bigl[(\mu\nu|P)^{x}
    - \sum_{Q} (P|Q)^{x}\,\bar{B}^{Q}_{\mu\nu}\Bigr],
  \label{eq:df-xi}
\end{equation}
where $C_{\mu i}$ is the coefficient of $\phi_\mu$ in the occupied orbital $i$.
The DF Hessian workload of the three-center ERIs (resp.\ the metric) has the same distribution lists
as the gradient workload, but its evaluator computes second derivatives, with the total angular
momentum raised by two.
Its epilogue contracts the derivative integrals with $\Gamma^{Q}_{\mu\nu}$ (resp.\ $\Gamma_{PQ}$) and
adds the result to $\mathbf{H}$, and the screening weight $W_{pq}$ is the largest
$|\Gamma^{Q}_{\mu\nu}|$ (resp.\ $|\Gamma_{PQ}|$) in the block.
The response of the orbitals to the nuclear displacements adds further terms to $\mathbf{H}$. It
requires solving the coupled-perturbed HF equations and lies outside the framework; GBra solves these
equations with JAX.

\begin{figure}
  \centering
  \includegraphics{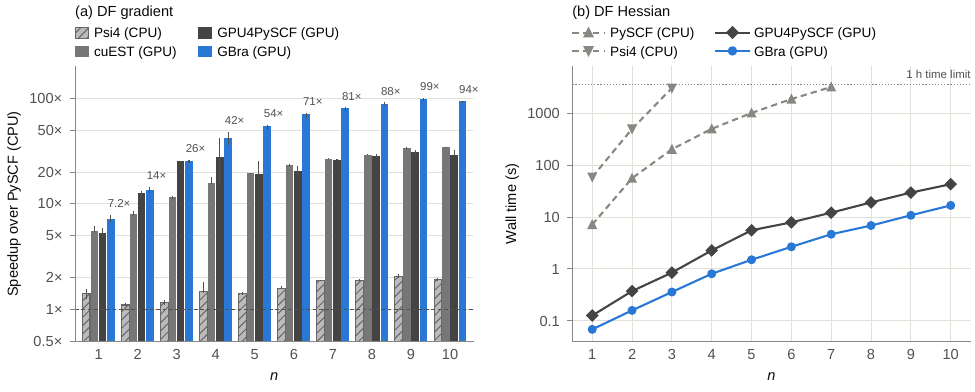}
  \caption{Two-electron part of the nuclear gradient (a) and Hessian (b) with density fitting
    (DF), for benzene clusters (C\textsubscript{6}H\textsubscript{6})\textsubscript{\textit{n}},
    def2-SVP basis with the def2-universal-JKFIT auxiliary basis. (a) Speedup over PySCF (CPU).
    Bars: median PySCF wall time divided
    by the median wall time of each code (five repetitions for the GPU codes, three for PySCF and
    Psi4). For cuEST, the time is the creation of its integral plan plus the derivative call.
    Dashed line: PySCF (1$\times$).
    (b) Median wall time of each code for computing the second derivatives of the Coulomb and
    exchange energy at the self-consistent density, with the auxiliary-basis response and without
    the orbital response (three repetitions for the GPU codes, one to three for PySCF and Psi4).
    Missing points: the run exceeds the 1~h time limit (dotted line).}
  \label{fig:df-grad-speedup}
\end{figure}

In Figure~\ref{fig:df-grad-speedup}, the wall times of GBra for the gradient and the Hessian
are juxtaposed against those of PySCF, Psi4, and GPU4PySCF (cuEST is also used in the gradient comparison; it does
not compute two-electron second derivatives). We compute both derivatives at the converged RHF
density of each benzene cluster (the clusters are cut from the crystal, so they do not have
equilibrium geometries), with the same basis sets used in the DF build experiment (def2-SVP and
def2-universal-JKFIT). Each timing covers
the computation from the converged density to the two-electron part of the gradient or of the
Hessian. It includes the three-center ERIs, the metric, the fit, and the coefficients of
Eq.~\eqref{eq:df-gamma}, and for the Hessian also the vectors of Eq.~\eqref{eq:df-xi} but not the
orbital response.
For cuEST,
the gradient time is the creation of its integral plan plus the derivative call. All GPU timings
follow one warm-up call. The CPU codes get one warm-up call for the
gradient and none for the Hessian.
GBra is the fastest code for both derivatives at every cluster size. For the gradient
(Figure~\ref{fig:df-grad-speedup}a), its speedup over PySCF grows with the cluster size and reaches
$94\times$ for (C\textsubscript{6}H\textsubscript{6})\textsubscript{10}. GPU4PySCF comes close to
GBra for the smallest clusters, but for (C\textsubscript{6}H\textsubscript{6})\textsubscript{10}
GBra is at least $2.7\times$ faster than the other GPU codes. For the Hessian
(Figure~\ref{fig:df-grad-speedup}b), GBra is $1.8\times$ to $3.7\times$ faster than GPU4PySCF. The
gradients of GBra, cuEST, and PySCF agree with that of GPU4PySCF to within
$3 \times 10^{-9}~E_\mathrm{h}$/bohr, and the Hessians of GBra and PySCF agree with that of
GPU4PySCF to within $6.8 \times 10^{-7}~E_\mathrm{h}$/bohr$^2$.

\subsection{Periodic systems: range-separated density fitting}
\label{sec:periodic}

In HF and DFT calculations for periodic systems, the matrices $\mathbf{J}^\mathbf{k}$ and $\mathbf{K}^\mathbf{k}$
are needed at each $k$-point of a mesh of $N_k = N_1 \times N_2 \times N_3$ points. They are built
from integrals over Bloch functions, which are lattice sums over the images of the basis functions.
This subsection shows how the framework computes these integrals with
RSGDF and compares the integral build of GBra with those of PySCF and GPU4PySCF.
RSGDF\cite{Ye2021} applies DF at each $k$-point pair $(\mathbf{k}_1, \mathbf{k}_2)$. It fits the
product $\phi_{\mu\mathbf{k}_1}^{*}\phi_{\nu\mathbf{k}_2}$ of two Bloch functions with auxiliary Bloch
functions at the difference $\mathbf{k}_{12} = \mathbf{k}_2 - \mathbf{k}_1$. By translational symmetry,
the three-center ERIs and the metric of this fit are lattice sums of the integrals of
Section~\ref{sec:distributions}:
\begin{equation}
  (\mu\nu|Q)^{\mathbf{k}_1\mathbf{k}_2} = \sum_{\mathbf{m}\mathbf{n}}
    \mathrm{e}^{\mathrm{i}(\mathbf{k}_2\cdot\mathbf{n} - \mathbf{k}_1\cdot\mathbf{m})}\,
    (\mu_\mathbf{m}\nu_\mathbf{n}|Q_\mathbf{0}), \qquad
  V^{\mathbf{k}_{12}}_{PQ} = \sum_{\mathbf{m}} \mathrm{e}^{-\mathrm{i}\mathbf{k}_{12}\cdot\mathbf{m}}\,
    (P_\mathbf{m}|Q_\mathbf{0}).
  \label{eq:rsgdf-sums}
\end{equation}
With the Coulomb operator, these sums
do not converge absolutely. RSGDF therefore splits the Coulomb operator into a short-range operator
$g_\omega^\mathrm{SR}$ and a long-range operator $g_\omega^\mathrm{LR}$. For example, the
three-center ERIs split into
\begin{equation}
  (\mu\nu|Q)^{\mathbf{k}_1\mathbf{k}_2}
  = (\mu\nu|g_\omega^\mathrm{SR}|Q)^{\mathbf{k}_1\mathbf{k}_2}
  + (\mu\nu|g_\omega^\mathrm{LR}|Q)^{\mathbf{k}_1\mathbf{k}_2}, \qquad
  g_\omega^\mathrm{SR} = \frac{\mathrm{erfc}(\omega r_{12})}{r_{12}}, \quad
  g_\omega^\mathrm{LR} = \frac{\mathrm{erf}(\omega r_{12})}{r_{12}},
  \label{eq:rs-split}
\end{equation}
where each term on the right is the lattice sum of Eq.~\eqref{eq:rsgdf-sums} with
$g_\omega^\mathrm{SR}$ or $g_\omega^\mathrm{LR}$ in place of $r_{12}^{-1}$.
The short-range operator decays like a Gaussian
with distance, so the sums of the short-range integrals converge quickly in real space. The sums of
the long-range integrals are evaluated in reciprocal space, where they run over the vectors
$\mathbf{G} + \mathbf{k}_{12}$. There the long-range operator becomes the factor
$4\pi\,\mathrm{e}^{-|\mathbf{G} + \mathbf{k}_{12}|^2/4\omega^2}/|\mathbf{G} + \mathbf{k}_{12}|^2$,
which also decays like a Gaussian, so a small number of plane waves suffices. The metric is split
in the same way, and its short-range and long-range parts are computed like those of the
three-center ERIs. A larger $\omega$ shortens the real-space sums but needs more plane waves, so
$\omega$ balances the costs of the two parts.\cite{Ye2021}

The framework computes the short-range parts through the two RSGDF workloads of
Table~\ref{tab:workloads}. In the three-center workload, the bra list holds the image pairs
$\chi_{ab}^{\mathbf{m}\mathbf{n}}$ and the ket list holds the auxiliary shells $Q$ of the reference
cell. Its evaluator uses the operator $g_\omega^\mathrm{SR}$ and computes no derivatives. Only finitely many image pairs are needed, because the product
$\phi_a^\mathbf{m}\phi_b^\mathbf{n}$ is negligible unless the two images overlap, and the short-range
integrals are negligible unless the pair lies near the reference cell. For a $k$-point mesh that
contains the $\Gamma$ point, the phases in Eq.~\eqref{eq:rsgdf-sums} do not change when $\mathbf{m}$
or $\mathbf{n}$ is translated by a lattice vector of the Born--von K\'arm\'an (BvK) supercell of the
mesh, which contains $N_k$ cells.\cite{Ye2021}
The short-range integrals can therefore be folded into the BvK supercell,
\begin{equation}
  (\mu_{\tilde{\mathbf{m}}}\nu_{\tilde{\mathbf{n}}}|g_\omega^\mathrm{SR}|Q_\mathbf{0})^\mathrm{BvK}
    = \sum_{\mathbf{m} \mapsto \tilde{\mathbf{m}}} \, \sum_{\mathbf{n} \mapsto \tilde{\mathbf{n}}}
    (\mu_\mathbf{m}\nu_\mathbf{n}|g_\omega^\mathrm{SR}|Q_\mathbf{0}),
  \label{eq:bvk-fold}
\end{equation}
where $\tilde{\mathbf{m}}$ and $\tilde{\mathbf{n}}$ run over the $N_k$ cells of the supercell, and
$\mathbf{m} \mapsto \tilde{\mathbf{m}}$ means that $\mathbf{m}$ folds to $\tilde{\mathbf{m}}$, so
$\mathbf{m} - \tilde{\mathbf{m}}$ is a lattice vector of the supercell.
The short-range part of Eq.~\eqref{eq:rs-split} then becomes a sum over the cells of the supercell:
\begin{equation}
  (\mu\nu|g_\omega^\mathrm{SR}|Q)^{\mathbf{k}_1\mathbf{k}_2}
  = \sum_{\tilde{\mathbf{m}}\tilde{\mathbf{n}}}
    \mathrm{e}^{\mathrm{i}(\mathbf{k}_2\cdot\tilde{\mathbf{n}} - \mathbf{k}_1\cdot\tilde{\mathbf{m}})}\,
    (\mu_{\tilde{\mathbf{m}}}\nu_{\tilde{\mathbf{n}}}|g_\omega^\mathrm{SR}|Q_\mathbf{0})^\mathrm{BvK}.
  \label{eq:bvk-sum}
\end{equation}
The epilogue carries out the fold of Eq.~\eqref{eq:bvk-fold}. It adds the integral block of each
image pair to the folded block of the cells $\tilde{\mathbf{m}}$ and $\tilde{\mathbf{n}}$. In the
metric workload, the bra list holds the images $\phi_P^\mathbf{m}$ of the auxiliary shells and the
ket list holds the auxiliary shells $Q$ of the reference cell. Because
$(P_\mathbf{m}|Q_\mathbf{0}) = (Q_{-\mathbf{m}}|P_\mathbf{0})$, only one of these two tuples is
computed. The epilogue of the metric workload folds each block into the BvK supercell in the same
way. Both epilogues store the integrals, so the weight $W_{pq}$ in Eq.~\eqref{eq:screening} is 1, as
in the molecular DF integral build.

Outside the framework, a transform applies the phases on the right side of Eq.~\eqref{eq:bvk-sum}
to the folded tensor, and the phases $\mathrm{e}^{-\mathrm{i}\mathbf{k}_{12}\cdot\tilde{\mathbf{m}}}$
to the folded metric. GBra forms the tensor only at the symmetry-unique $k$-point pairs. It
computes the long-range parts in reciprocal space with JAX and adds them to the short-range parts. At
$\mathbf{k}_{12} = \mathbf{0}$, the term of the reciprocal lattice vector $\mathbf{G} = \mathbf{0}$
diverges and is left out, and the finite $\mathbf{G} = \mathbf{0}$ component of the
short-range sums is subtracted, as in the original RSGDF algorithm.\cite{Ye2021}
GBra then computes the fit at each
$k$-point pair as in Eq.~\eqref{eq:df-fit}, with $\mathbf{V}^{\mathbf{k}_{12}}$ in place of
$\mathbf{V}$.

\begin{figure}
  \centering
  \includegraphics{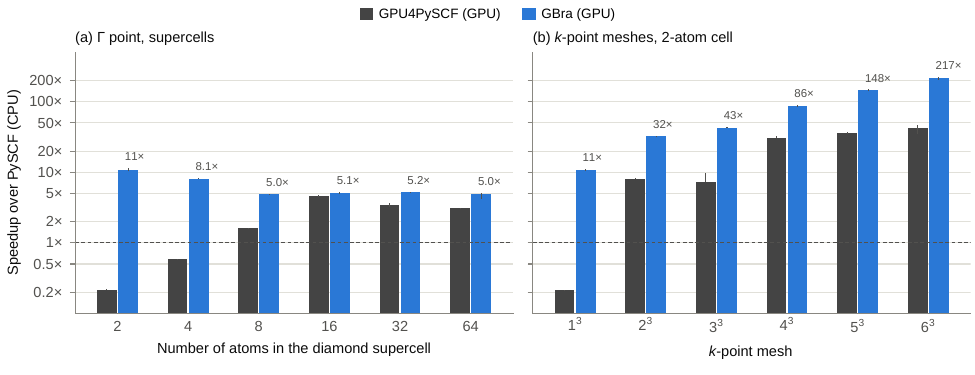}
  \caption{Speedup over PySCF (CPU) for the integral build of range-separated density fitting (DF)
    in diamond, SZV-GTH basis with an even-tempered auxiliary
    basis (ETB). (a) $\Gamma$ point, supercells with 2--64 atoms. (b) Two-atom cell,
    $k$-point meshes $1^3$--$6^3$. The build covers the density-independent
    DF tensor: short-range three-center integrals in real space, long-range three-center
    integrals in reciprocal space, the two-center metric, and the fit.
    Bars: median PySCF wall time divided by the median wall time of each code, each
    over three builds. Dashed line: PySCF (1$\times$).}
  \label{fig:pbc-df-build}
\end{figure}

In Figure~\ref{fig:pbc-df-build}, the wall times of GBra for the RSGDF integral build are compared with
those of PySCF and GPU4PySCF. The test system is diamond, with the SZV-GTH basis\cite{VandeVondele2005} and an
even-tempered auxiliary basis. The cost of the build grows with the number of atoms in the cell
and with the number of $k$-points, and the two panels of Figure~\ref{fig:pbc-df-build} display these
dependencies separately. Figure~\ref{fig:pbc-df-build}a uses supercells with 2 to 64 atoms at the $\Gamma$ point,
and Figure~\ref{fig:pbc-df-build}b uses the two-atom cell with $k$-point meshes from $1^3$ to $6^3$
($N_k = 1$ to 216). Each timing covers the build of the DF tensor:
the short-range and long-range three-center ERIs, the metric, and the fit.
PySCF and GPU4PySCF use their default
values of the range-separation parameter $\omega$, and GBra's default rule chooses $\omega$ to
minimize its estimated build time.
Each wall time is the median of the last three builds of a code.
GBra is the fastest code for every supercell and every $k$-point mesh. At the $\Gamma$ point
(Figure~\ref{fig:pbc-df-build}a), it is about $5\times$ faster than PySCF from 8 atoms on.
GPU4PySCF is slower than PySCF for the two smallest cells, and from 16 atoms on, GBra is $1.1\times$
to $1.6\times$ faster than GPU4PySCF. For the two-atom cell (Figure~\ref{fig:pbc-df-build}b), the
speedup of GBra over PySCF grows with the $k$-point mesh and reaches $217\times$ for $6^3$. From
$2^3$ on, GBra is $2.8\times$ to $5.9\times$ faster than GPU4PySCF.

\subsection{Multi-GPU scaling}
\label{sec:mg-scaling}

We have run the direct J/K build and the DF build of Section~\ref{sec:molecular-jk} on up to eight GPUs with the
multi-GPU extension of Section~\ref{sec:multigpu}. The direct J/K build has a contracting epilogue.
Its batches are therefore assigned to the GPUs by the LPT rule with estimated evaluation times, and
the $\mathbf{J}$ and $\mathbf{K}$ matrices of the GPUs are summed once per build. The DF build stores the fitted tensor
$B^{P}_{\mu\nu}$ of Eq.~\eqref{eq:df-fit}, and each of its elements depends on the integral blocks of
many batches. Each GPU therefore stores $B^{P}_{\mu\nu}$ for one contiguous block of auxiliary
shells, and the blocks divide the auxiliary functions nearly evenly among the GPUs. In each
J/K build that follows, every GPU contracts its part of the tensor with the occupied orbitals, and the $\mathbf{J}$ and $\mathbf{K}$
matrices of the GPUs are summed in the same way.

\begin{figure}
  \centering
  \includegraphics{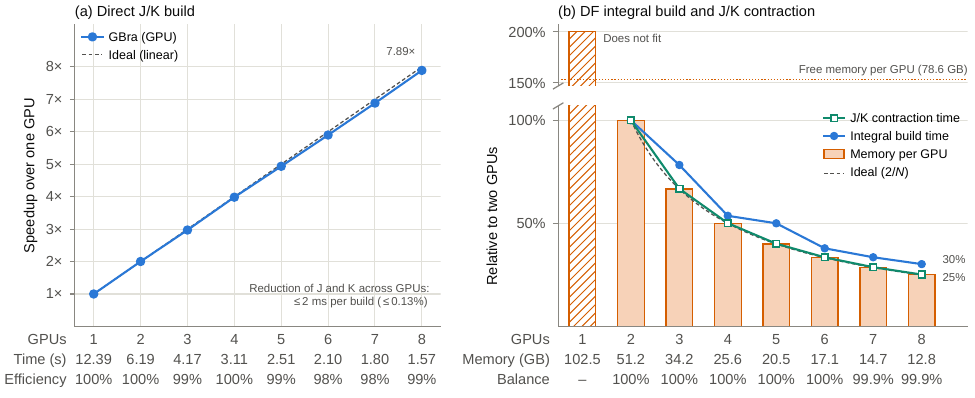}
  \caption{Multi-GPU strong scaling of GBra for the
    (C\textsubscript{6}H\textsubscript{6})\textsubscript{10} cluster, def2-TZVP basis. (a) Direct J/K build. Speedup: wall time on one GPU divided by the wall
    time on $N$ GPUs, both as listed below the axis; times are means over five repetitions. Rows
    below the axis: wall time per J/K build and parallel efficiency (speedup divided by $N$). (b) DF with the
    def2-universal-JKFIT auxiliary basis; the fitted DF tensor
    (102.5~GB) is distributed across the GPUs. Bars: largest share over the GPUs;
    lines: integral build time and J/K contraction time; each as a percentage of its value on two
    GPUs.
    Rows below the axis: memory per
    GPU and storage balance (mean share divided by the largest share). Dashed lines in both panels: ideal scaling.}
  \label{fig:mg-scaling}
\end{figure}

In Figure~\ref{fig:mg-scaling}, the strong scaling of both builds for
(C\textsubscript{6}H\textsubscript{6})\textsubscript{10} with the def2-TZVP basis, the largest system
of Figure~\ref{fig:jk-speedup}a, is evident. For DF, we use def2-TZVP with the def2-universal-JKFIT auxiliary
basis. Both builds ran on one node with eight NVIDIA A100 GPUs (80~GB). With these basis sets, the
fitted tensor takes 102.5~GB, more than the 78.6~GB of free memory on one GPU. Section~\ref{sec:molecular-jk}
therefore used def2-SVP for DF, and here two GPUs are the reference. Each GPU times its own part of
a build, and we report the largest of these times, because the build ends when the last GPU
finishes.
The direct
build scales almost ideally: on eight GPUs, it is $7.89\times$ faster than on one GPU, and the
parallel efficiency is 98\% or higher at every GPU count. Summing $\mathbf{J}$ and $\mathbf{K}$ over the GPUs takes at most
2~ms per build.
In DF, the memory per GPU falls in proportion to the number of GPUs. The J/K contraction time
also falls in proportion, and summing $\mathbf{J}$ and $\mathbf{K}$ adds
at most 3~ms. The integral build scales less well: on eight GPUs, it takes 30\% of its two-GPU time, against
25\% for ideal scaling. Its time matters less than the contraction time, because a calculation
builds the DF integrals once per geometry but contracts them in every SCF iteration.

\subsection{End-to-end calculations}
\label{sec:end-to-end}

The data compiled in the preceding sections are the times of single builds of the integrals, of $\mathbf{J}$ and $\mathbf{K}$, and
of the gradient. In a calculation, these builds are steps of a longer procedure. An HF calculation
builds $\mathbf{J}$ and $\mathbf{K}$ in every SCF iteration (or only $\mathbf{J}$ for non-hybrid
DFT), and a geometry optimization repeats this
calculation and the gradient at every geometry. The time of the whole procedure is what matters in
practice. This section therefore reports on the timings of complete HF calculations and geometry optimizations. For these
calculations, we implemented an in-house program written in JAX that calls GBra for the integrals. In an HF
calculation, each SCF iteration builds $\mathbf{J}$ and $\mathbf{K}$ with GBra and does the other operations with JAX on the GPU,
which include the diagonalization of the Fock matrix and the direct inversion in the iterative subspace (DIIS)
extrapolation\cite{Pulay1980,Pulay1982} to accelerate the convergence.
In a geometry optimization, the program uses a quasi-Newton minimizer in internal coordinates with
Broyden--Fletcher--Goldfarb--Shanno (BFGS) updates of the model Hessian of
Schlegel.\cite{Schlegel1984}

\begin{figure}
  \centering
  \includegraphics{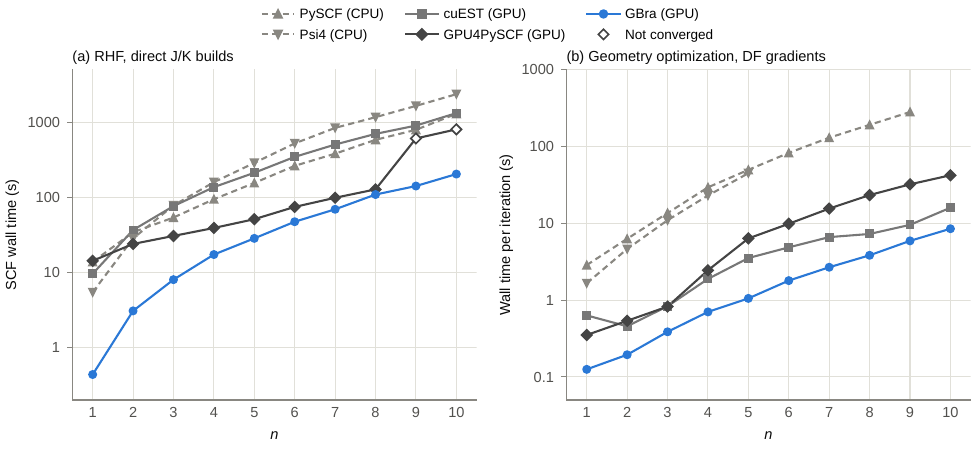}
  \caption{End-to-end calculations for benzene clusters
    (C\textsubscript{6}H\textsubscript{6})\textsubscript{\textit{n}}.
    (a) RHF with direct J/K builds, def2-TZVP basis: wall time of the
    SCF iterations. Open markers: not converged within 100 cycles. (b) Geometry optimization with
    DF gradients: wall time of one optimization iteration (the SCF and the gradient), the median of
    the iterations from the third on. Missing points: the run exceeds the 1~h time limit.}
  \label{fig:scf}
\end{figure}

Figure~\ref{fig:scf}a gives the wall time of complete restricted
HF (RHF) calculations with direct J/K builds, for the benzene clusters of
Figure~\ref{fig:jk-speedup}a with the def2-TZVP basis, and Table~\ref{tab:scf} lists the
iteration counts, the cost per iteration, and the converged energies for $n = 3$, 6, and 9. The SCF stops when the
energy changes by less than $10^{-10}~E_\mathrm{h}$ and the orbital gradient is below $10^{-6}$ in
the norm of each code (cuEST applies only the gradient criterion), or after 100 cycles. The time
runs from the first Fock build to the end of the SCF, without the initial guess and the
one-electron integrals. With its default settings, GPU4PySCF does not reach these criteria
within 100 cycles for $n = 9$ and $n = 10$.
GBra completes the SCF in the shortest time for every cluster. On average over the
clusters, it is $7.3\times$ faster than PySCF and $10.7\times$ faster than Psi4. Among the GPU
codes, it is on average $8.6\times$ faster than cuEST and $3.2\times$ faster than GPU4PySCF. These speedups are
not directly comparable to those displayed in Figure~\ref{fig:jk-speedup}a.
There, every code builds
$\mathbf{J}$ and $\mathbf{K}$ once from the same random density matrix. In an SCF calculation,
$\mathbf{J}$ and $\mathbf{K}$ are not built from the same density matrix, because each code has its own SCF algorithm and its
own strategy for the integrals. For example, a code may build $\mathbf{J}$ and $\mathbf{K}$ from the
change of the density matrix between two iterations instead of from the full density matrix, and it
may adapt the screening threshold during the SCF.

\begin{table}
  \caption{RHF Calculations with Direct J/K Builds for
    (C\textsubscript{6}H\textsubscript{6})\textsubscript{\textit{n}}}
  \label{tab:scf}
  \centering
  \scriptsize
  \setlength{\tabcolsep}{4pt}
  \renewcommand{\arraystretch}{1.1}
  \begin{tabular}{@{}l*{7}{c}@{}}
  \hline
  Code & Iterations & Fock builds & SCF time (s) & Per iter.\ (s)
    & J/K (s)\textsuperscript{\emph{a}} & Per J/K (s)\textsuperscript{\emph{a}}
    & $\Delta E$ ($E_\mathrm{h}$)\textsuperscript{\emph{b}} \\
  \hline
  \emph{$n = 3$} \\
  Psi4 & 13 & 13 & 77.9 & 5.99 & 73.9 & 5.69 & -- \\
  PySCF & 13 & 15 & 53.8 & 4.14 & 51.5 & 3.96 & $-3.2 \times 10^{-11}$ \\
  cuEST & 12 & 12 & 76.3 & 6.36 & 76.0 & 6.33 & $-6.0 \times 10^{-10}$ \\
  GPU4PySCF & 13 & 14 & 30.6 & 2.35 & 30.4 & 2.34 & $+2.4 \times 10^{-10}$ \\
  GBra & 13 & 15 & 8.01 & 0.616 & 7.84 & 0.603 & $+1.8 \times 10^{-10}$ \\
  \hline
  \emph{$n = 6$} \\
  Psi4 & 14 & 14 & 522 & 37.3 & 510 & 36.5 & -- \\
  PySCF & 14 & 16 & 262 & 18.7 & 252 & 18.0 & $-2.0 \times 10^{-10}$ \\
  cuEST & 12 & 12 & 345 & 28.8 & 345 & 28.7 & $-1.6 \times 10^{-9}$ \\
  GPU4PySCF & 14 & 15 & 74.5 & 5.32 & 74.0 & 5.29 & $+9.5 \times 10^{-10}$ \\
  GBra & 14 & 16 & 47.3 & 3.38 & 46.9 & 3.35 & $+5.5 \times 10^{-10}$ \\
  \hline
  \emph{$n = 9$} \\
  Psi4 & 14 & 14 & 1648 & 118 & 1625 & 116 & -- \\
  PySCF & 15 & 17 & 792 & 52.8 & 759 & 50.6 & $-1.5 \times 10^{-10}$ \\
  cuEST & 12 & 12 & 902 & 75.1 & 901 & 75.1 & $-4.4 \times 10^{-9}$ \\
  GPU4PySCF & n.c. & n.c. & n.c. & n.c. & n.c. & n.c. & n.c. \\
  GBra & 15 & 17 & 141 & 9.42 & 140 & 9.35 & $+9.5 \times 10^{-10}$ \\
  \hline
  \end{tabular}

  \vspace{4pt}\raggedright\scriptsize
  \textsuperscript{\emph{a}}Time of all J/K builds in the SCF, in total (J/K) and divided by the
  number of iterations (per J/K).
  \textsuperscript{\emph{b}}Total energy minus that of Psi4.
  n.c.: not converged within 100 cycles.
\end{table}

Figure~\ref{fig:scf}b displays the wall time per iteration of geometry optimizations with DF
integrals and gradients, for the same clusters, and Table~\ref{tab:geo-opt} lists the iteration counts, the
optimization times, and the final energies for $n = 3$, 6, and 9.
An optimization iteration is one SCF calculation and one gradient. We compare the performances of the codes by the time
of one iteration, because they employ different optimizers and thus take different numbers of
iterations to attain convergence of geometry optimizations. GBra has the shortest iteration time for every cluster. On average over the clusters, it
is $40\times$ faster than PySCF and $26\times$ faster than Psi4. Among the GPU codes, it is on
average $2.5\times$ faster than cuEST and $4.2\times$ faster than GPU4PySCF. For
the calculations in Table~\ref{tab:geo-opt}, GBra is also the fastest code for the whole optimization. It is
$1.6\times$ to $2.7\times$ faster than cuEST and $2.0\times$ to
$5.1\times$ faster than GPU4PySCF. It takes seven or eight iterations, against nine or ten for
PySCF, cuEST, and GPU4PySCF, and it ends at a lower energy than the other codes for all three
clusters.
\begin{table}
  \caption{Geometry Optimizations with DF Gradients for
    (C\textsubscript{6}H\textsubscript{6})\textsubscript{\textit{n}}}
  \label{tab:geo-opt}
  \centering
  \scriptsize
  \setlength{\tabcolsep}{4pt}
  \renewcommand{\arraystretch}{1.1}
  \begin{tabular}{@{}l*{6}{c}@{}}
  \hline
  Code & Iterations & Time (s)\textsuperscript{\emph{a}} & Per iter.\ (s)\textsuperscript{\emph{b}}
    & Per DF build (s)\textsuperscript{\emph{b}} & Per 2e gradient (s)\textsuperscript{\emph{b}}
    & $\Delta E$ ($E_\mathrm{h}$)\textsuperscript{\emph{c}} \\
  \hline
  \emph{$n = 3$} \\
  Psi4 & 19 & 214 & 11.0 (17.5) & 1.57 (2.15) & 3.71 (3.92) & $+6.1 \times 10^{-7}$ \\
  PySCF & 9 & 125 & 13.6 (15.0) & 0.628 (0.699) & 5.14 (5.10) & $+3.5 \times 10^{-7}$ \\
  cuEST & 9 & 31.1 & 0.832 (24.4) & 0.126 (0.166) & 0.297 (0.314) & $+3.5 \times 10^{-7}$ \\
  GPU4PySCF & 9 & 38.8 & 0.823 (32.1) & 0.108 (18.3) & 0.176 (1.72) & $+3.5 \times 10^{-7}$ \\
  GBra & 7 & 19.6 & 0.386 (12.1) & 0.0544 (0.572) & 0.0354 (1.69) & $+5.8 \times 10^{-8}$ \\
  \hline
  \emph{$n = 6$} \\
  Psi4 & t.l. & t.l. & t.l. & t.l. & t.l. & t.l. \\
  PySCF & 9 & 766 & 82.6 (95.9) & 4.74 (5.62) & 40.2 (40.2) & $+1.3 \times 10^{-6}$ \\
  cuEST & 9 & 84.0 & 4.86 (42.6) & 0.554 (0.566) & 1.50 (1.49) & $+1.3 \times 10^{-6}$ \\
  GPU4PySCF & 9 & 128 & 9.86 (45.6) & 0.334 (17.9) & 2.00 (4.42) & $+1.3 \times 10^{-6}$ \\
  GBra & 7 & 30.6 & 1.79 (14.7) & 0.261 (0.993) & 0.210 (1.67) & $+7.4 \times 10^{-7}$ \\
  \hline
  \emph{$n = 9$} \\
  Psi4 & t.l. & t.l. & t.l. & t.l. & t.l. & t.l. \\
  PySCF & 10 & 2902 & 281 (332) & 17.8 (26.6) & 141 (140) & $+2.6 \times 10^{-6}$ \\
  cuEST & 10 & 135 & 9.54 (47.2) & 1.47 (1.45) & 2.94 (3.00) & $+2.6 \times 10^{-6}$ \\
  GPU4PySCF & 10 & 376 & 32.2 (74.0) & 1.02 (19.7) & 4.79 (8.08) & $+2.6 \times 10^{-6}$ \\
  GBra & 8 & 74.1 & 5.90 (25.1) & 0.777 (1.69) & 0.781 (3.20) & $+2.0 \times 10^{-6}$ \\
  \hline
  \end{tabular}

  \vspace{4pt}\raggedright\scriptsize
  \textsuperscript{\emph{a}}Wall time of the optimization.
  \textsuperscript{\emph{b}}Wall time of one optimization iteration (the SCF and the gradient), of one
  DF integral build, and of the two-electron part of the gradient: the median from the third on,
  followed in parentheses by the first of the run, which includes just-in-time (JIT) compilation.
  \textsuperscript{\emph{c}}Final energy minus that of the reference structure.
  t.l.: exceeds the 1~h time limit.
\end{table}

\subsection{Hardware sensitivity}
\label{sec:hardware}

\begin{figure}
  \centering
  \includegraphics{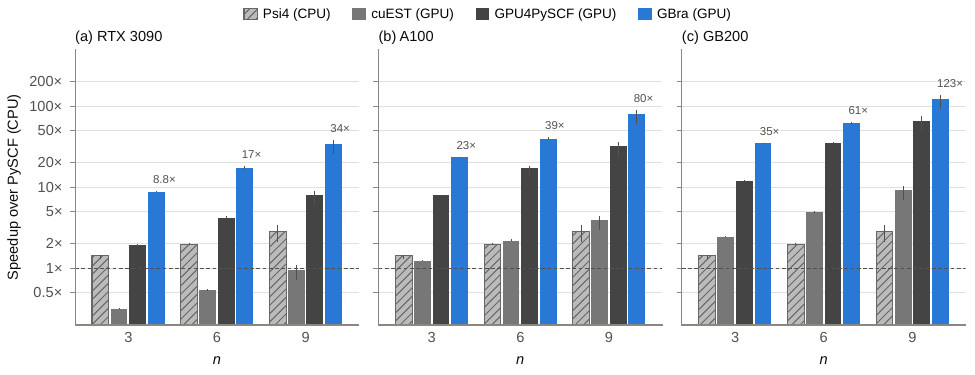}
  \caption{Speedup over PySCF (CPU) of the direct J/K build on three GPUs, for benzene clusters
    (C\textsubscript{6}H\textsubscript{6})\textsubscript{\textit{n}}, def2-TZVP basis. (a) NVIDIA GeForce RTX 3090. (b) NVIDIA A100. (c) NVIDIA
    GB200. Bars: median PySCF wall time divided by the median wall time of each code over five
    repetitions. PySCF and Psi4 ran only on the host of the A100 (two AMD EPYC 7643 CPUs), so all
    three panels use the same CPU timings. Dashed line: PySCF (1$\times$).}
  \label{fig:hw-speedup}
\end{figure}

All of the aforementioned numerical experiments ran on a particular GPU model, namely the NVIDIA A100. GPUs differ in their throughput,
in their memory, and in how fast they compute in FP64 relative to FP32, and the codes need not
respond to these differences in the same way. A comparison on one model therefore need not hold on
another. This section tests whether the performance of GBra relative to the other codes depends on the
GPU, with the direct J/K build as the example.
Figure~\ref{fig:hw-speedup} repeats the direct J/K comparison of Figure~\ref{fig:jk-speedup}a
on three GPUs. The RTX~3090 is a consumer GPU, and the
GB200 is a newer data-center GPU than the A100.
We use three of the clusters and the settings of Figure~\ref{fig:jk-speedup}a. The GPU codes ran on
each GPU. For PySCF and Psi4, we reuse the timings of
Figure~\ref{fig:jk-speedup}a on the AMD EPYC CPUs and do not rerun them. Each wall time is
the median of five builds after one warm-up call.
GBra is the fastest code on every GPU and for every cluster, and GPU4PySCF is the second
fastest. The margin of GBra over GPU4PySCF is largest on the RTX~3090, where GBra is $4.1\times$
to $4.5\times$ faster, against $2.3\times$ to $2.9\times$ on the A100. We attribute this
difference mainly to mixed precision (Section~\ref{sec:accuracy}). GBra evaluates part of the
integrals in FP32, so its advantage grows with the FP32 throughput of the GPU relative to its FP64
throughput. On the A100, the peak FP32 throughput is twice the FP64 throughput (19.5 against
9.7~TFLOPS),\cite{NvidiaA100} while on the RTX~3090, it is 64 times the FP64 throughput (35.6 against
0.56~TFLOPS).\cite{NvidiaGA102} The GB200 has the same ratio as the A100,\cite{NvidiaGB200} and the
margin on it is close to that on the A100, $1.8\times$ to $2.9\times$. cuEST is slower than
GPU4PySCF on every GPU, and on the RTX~3090 it is also slower than PySCF.

\section{Conclusions}
\label{sec:conclusions}

We have presented a unified framework for computing ERIs of molecules and solids on GPUs. It treats every ERI computation
as integrals between bra and ket charge distributions over the screened bra--ket tuples, with three
components defining a workload: the distribution lists, the evaluator, and the epilogue. The
workloads for molecules and for solids differ only in these components, so one framework serves
both. The framework is GPU-native. Screening, sorting, evaluation, and the epilogue all run on the GPU, and
the host only enumerates the batches and launches the kernels. The data passed between these steps
and the outputs stay in GPU memory, and on a single GPU, no data are copied from
the GPU to the host. On several GPUs, the
GPUs exchange only the inputs and the outputs of each contraction. We implemented the framework
in GBra, our in-house integral package. With this one algorithm, GBra computes the direct J/K build, the DF integrals with their first
and second derivatives, and the short-range integrals of periodic RSGDF, on a single GPU or on
multiple GPUs.

In the benchmarks on benzene clusters and on diamond, GBra turns out to be the fastest code for every integral
build and every system tested. For (C\textsubscript{6}H\textsubscript{6})\textsubscript{10}
with the def2-TZVP basis, the direct J/K build takes 12.3~s. It is $61\times$ faster than PySCF and
about $2.4\times$ faster than GPU4PySCF. For the same cluster, the DF gradient is $94\times$ faster
than PySCF, and for diamond with a $6^3$ $k$-point mesh, the RSGDF build is $217\times$ faster than
PySCF.
The multi-GPU scaling is
almost ideal. On eight GPUs, the direct J/K build is $7.89\times$ faster than on one GPU. For DF,
the memory per GPU and the time of the J/K contraction fall in proportion to the number of GPUs,
so the GPUs together hold a fitted tensor that does not fit in the memory of one GPU. Complete HF calculations
and geometry optimizations show that the advantage carries over from single builds to whole
calculations.

This implementation has limitations, some of them pointing to directions for a follow-up work. The advantage of
the four-center kernels decreases for basis sets with $g$ functions, to $1.9\times$ over GPU4PySCF for
cc-pVQZ. The integral blocks and intermediates of high angular momentum occupy more registers and
shared memory, so the GPU runs fewer threads at the same time. The DF build keeps the fitted tensor
in GPU memory, so the total memory of the GPUs limits the size of the system. The framework covers the calculation of ERIs only.
A natural next step is therefore
to integrate GBra into a GPU-native electronic structure package, which would support more
applications. In this direction, it is particularly interesting to incorporate the multi-GPU integral
computation into a distributed GPU-based electronic structure package.
The framework could also be used in correlated calculations, where a contracting
epilogue would perform the first index transformation from atomic to molecular orbitals. Methods such as second-order \mbox{M{\o}ller--Plesset} perturbation theory
(MP2) and coupled cluster with single and double excitations (CCSD) would then use the transformed
integrals.
In addition, the implementation is written in CUDA, and
extending it to other GPU architectures is another direction.

\titlespacing*{\section}{0pt}{2ex plus .5ex minus .2ex}{1ex plus .2ex}
\section*{Acknowledgments}
We thank the NVIDIA cuEST team for permission to publish the cuEST benchmarks.
Large language model (LLM) agents were used to assist in drafting this manuscript and
in implementing the framework in GBra. The authors reviewed, edited, and tested all AI-assisted text
and code, and they take full responsibility for the content of this article.

\bibliography{references}

\end{document}